\documentclass[11pt,a4paper]{article}
\usepackage[T1]{fontenc}
\usepackage[utf8]{inputenc}
\usepackage{amsmath,amsthm,mathtools}
\usepackage{libertine}
\usepackage[libertine]{newtxmath}
\usepackage[margin=1.0in,headheight=14pt]{geometry}
\usepackage{microtype,booktabs,array,enumitem}
\usepackage{tikz}
\usetikzlibrary{arrows.meta,calc,positioning}
\usepackage{xcolor}

\definecolor{linkblue}{RGB}{18,64,118}
\definecolor{datafill}{RGB}{238,244,250}
\definecolor{databorder}{RGB}{96,125,155}
\definecolor{auxfill}{RGB}{235,247,246}
\definecolor{auxborder}{RGB}{78,136,133}
\definecolor{medfill}{RGB}{252,243,232}
\definecolor{medborder}{RGB}{176,125,68}

\usepackage[colorlinks=true,allcolors=linkblue,pdftitle={The Local Hamiltonian problem on a line of qubits is QMA-complete}]{hyperref}
\usepackage[giveninits=true,maxbibnames=99,style=alphabetic,maxalphanames=4,minalphanames=3,backend=biber]{biblatex}
\usepackage{cleveref}

\AtEveryBibitem{\clearlist{language}}
\renewbibmacro*{doi+eprint+url}{%
  \iftoggle{bbx:doi}
    {\printfield{doi}}
    {}%
  \newunit\newblock
  \ifboolexpr{togl {bbx:eprint} and test {\iffieldundef{doi}}}
    {\usebibmacro{eprint}}
    {}%
  \newunit\newblock
  \ifboolexpr{togl {bbx:url} and test {\iffieldundef{doi}}  and test {\iffieldundef{eprint}}}
    {\usebibmacro{url+urldate}}
    {}}

\newtheorem{theorem}{Theorem}
\newtheorem{lemma}{Lemma}[section]
\newtheorem{proposition}[lemma]{Proposition}

\theoremstyle{definition}
\newtheorem{definition}{Definition}

\theoremstyle{remark}

\DeclareMathOperator{\im}{im}
\DeclareMathOperator{\Herm}{Herm}
\DeclareMathOperator{\Sym}{Sym}
\DeclareMathOperator{\diag}{diag}

\DeclareMathOperator{\dist}{dist}

\DeclareMathOperator{\poly}{poly}

\newcommand{\ii}{\mathrm{i}}
\newcommand{\C}{\mathbb{C}}
\newcommand{\N}{\mathbb{N}}
\newcommand{\R}{\mathbb{R}}
\newcommand{\bd}{\boldsymbol{d}}
\newcommand{\bw}{\boldsymbol{w}}
\newcommand{\bx}{\boldsymbol{x}}
\newcommand{\by}{\boldsymbol{y}}
\newcommand{\bz}{\boldsymbol{z}}
\newcommand{\Hw}{H_{\bw}}
\newcommand{\Hsym}{H_{\mathrm{sym}}}
\newcommand{\Uw}{U_{\bw}}
\newcommand{\Udata}{U_{\mathrm{data}}}
\newcommand{\ekw}[1]{e_{#1}(\bw)}

\newcommand{\lmin}{\lambda_{\min}}
\newcommand{\set}[1]{\{#1\}}

\newcommand{\edgediagram}{%
  \begin{tikzpicture}[
    font=\small,
    box/.style={rounded corners=2pt, draw, minimum height=1.05cm, align=center, inner xsep=6pt},
    databox/.style={box, fill=datafill, draw=databorder, minimum width=1.95cm},
    auxbox/.style={box, fill=auxfill, draw=auxborder, minimum width=2.2cm},
    medbox/.style={box, fill=medfill, draw=medborder, minimum width=2.55cm}
  ]
    \node[databox] (d1) {\textbf{Data $i$}\\{\footnotesize 7 qubits}};
    \node[auxbox, right=0.55cm of d1] (ar) {\textbf{Right aux.}\\{\footnotesize 63 qubits}};
    \node[medbox, right=1.30cm of ar] (med) {\textbf{Mediator}\\{\footnotesize 4096 qubits}};
    \node[auxbox, right=1.30cm of med] (al) {\textbf{Left aux.}\\{\footnotesize 63 qubits}};
    \node[databox, right=0.55cm of al] (d2) {\textbf{Data $i+1$}\\{\footnotesize 7 qubits}};

    \draw[thick] (d1.east) -- (ar.west);
    \draw[thick] (ar.east) -- node[above=4pt, font=\footnotesize] {$Z_L \otimes X_1$} (med.west);
    \draw[thick] (med.east) -- node[above=4pt, font=\footnotesize] {$Y_D \otimes Z_R$} (al.west);
    \draw[thick] (al.east) -- (d2.west);

    \node[below=3pt of ar, font=\footnotesize, text=auxborder!70!black] {$1 \longrightarrow 63^2$};
    \node[below=3pt of med, font=\footnotesize, text=medborder!80!black] {$w_1 = w_D = 1$};
    \node[below=3pt of al, font=\footnotesize, text=auxborder!70!black] {$63^2 \longleftarrow 1$};

    \draw[draw=black!60] ([yshift=-0.62cm]d1.south west) -- ++(0,-0.12cm)
      -- node[below=2pt, font=\footnotesize] {Site $i$, right side} ([yshift=-0.74cm]ar.south east) -- ++(0,0.12cm);
    \draw[draw=black!60] ([yshift=-0.62cm]al.south west) -- ++(0,-0.12cm)
      -- node[below=2pt, font=\footnotesize] {Site $i+1$, left side} ([yshift=-0.74cm]d2.south east) -- ++(0,0.12cm);
  \end{tikzpicture}%
}

\title{\bfseries The Local Hamiltonian problem\\on a line of qubits is QMA-complete}
\author{Sevag Gharibian\footnotemark[1] \and
        Georgios Karaiskos\footnotemark[2] \and
        Dorian Rudolph\footnotemark[1]}
\date{}
\hypersetup{pdfauthor={Sevag Gharibian, Georgios Karaiskos, Dorian Rudolph}}

\begin{document}
\begingroup
\renewcommand\thefootnote{\fnsymbol{footnote}}
\maketitle
\footnotetext[1]{Department of Computer Science and Institute for Photonic Quantum Systems (PhoQS), Paderborn University, Germany. Email: \{sevag.gharibian, dorian.rudolph\}@upb.de.}
\footnotetext[2]{Department of Computer Science, Paderborn University, Germany. Email: georgios.karaiskos@upb.de.}
\endgroup

\begin{abstract}
Estimating the ground energy of a local Hamiltonian is the canonical $\mathsf{QMA}$-complete problem, as established by Kitaev~\cite{KSV02}. Aharonov, Gottesman, Irani and Kempe~\hyperlink{cite.0@AGIK09}{[Commun.\ Math.\ Phys.\ 2009]} showed that the problem remains $\mathsf{QMA}$-complete for nearest-neighbor interactions on a one-dimensional chain of constant-dimensional particles. Hallgren, Nagaj and Narayanaswami~\hyperlink{cite.0@HNN13}{[Quantum Inf.\ Comput.\ 2013]} subsequently reduced the local dimension to eight. Whether the problem remains $\mathsf{QMA}$-complete for qubits has been open for nearly two decades.
In this work, we resolve this question affirmatively, even when restricted to XYZ interactions and local fields.
Our proof is a polynomial-time reduction from eight-level chains that replaces each qudit by a constant number of qubits. The key idea is to ``reshape'' arbitrary Hamiltonian interactions into diagonal ones, formally achieved via an appropriate logical encoding. We then show how to realize such diagonal Hamiltonians using only nearest-neighbor interactions and local fields, while preserving the ground energy to inverse-polynomial precision. All 2-body interactions in our output Hamiltonian are fixed; the input Hamiltonian we reduce from is encoded only via the length of the qubit chain, and the weight of single site $Z$ fields.
\end{abstract}

\section{Introduction}\label{sec:intro}

Kitaev~\cite{KSV02} showed that the Local Hamiltonian problem is $\mathsf{QMA}$-complete. Kempe, Kitaev and Regev~\cite{KKR06} later showed that this remains true even when each term acts on at most two qubits. Since Hamiltonians arising in physics are typically far more structured than arbitrary local Hamiltonians, a considerable body of work has investigated which physically motivated restrictions preserve $\mathsf{QMA}$-completeness.
For two-local qubit Hamiltonians on arbitrary interaction graphs, Cubitt and Montanaro~\cite{CM16} classified the complexity of the problem according to the allowed interactions. In particular, they showed that the XY interaction alone suffices for $\mathsf{QMA}$-completeness. Piddock and Montanaro~\cite{PM17} subsequently showed that this remains true even for antiferromagnetic XY interactions on a two-dimensional triangular lattice.

The question we address in this work goes back to Oliveira and Terhal~\cite{OT08}, who showed that the Local Hamiltonian problem remains $\mathsf{QMA}$-complete on a two-dimensional square lattice of qubits. In the same work, they expressed doubt that $\mathsf{QMA}$-completeness would persist on a linear chain of qubits.
In this work, we show that it does.

\paragraph{One-dimensional systems.}
There are good reasons to expect one-dimensional systems to be more tractable. Classically, constraint satisfaction problems on a line with a constant-size alphabet can be solved efficiently by dynamic programming. In the quantum setting, the unique ground state of a one-dimensional Hamiltonian with bounded nearest-neighbor interactions and a constant spectral gap obeys an area law~\cite{Has07} and can be approximated in polynomial time~\cite{LVV15}. Moreover, numerical methods such as the density matrix renormalization group~\cite{Whi92} have enjoyed remarkable success in the study of one-dimensional quantum systems.

It therefore came as a surprise when Aharonov, Gottesman, Irani and Kempe~\cite{AGIK09} showed that the Local Hamiltonian problem remains $\mathsf{QMA}$-complete for nearest-neighbor interactions on a chain of thirteen-level particles.\footnote{The original paper states the result for twelve levels. As noted in~\cite[p.~722, footnote~c]{HNN13}, adding a thirteenth level corrects an error in the construction.} Hallgren, Nagaj and Narayanaswami~\cite{HNN13} subsequently reduced the local dimension to eight. More recently, Zhou and Aharonov~\cite{ZA26} showed that eight levels also suffice for universal Hamiltonian simulation in one dimension.

Whether $\mathsf{QMA}$-completeness persists all the way down to qubits has remained open. This question was explicitly raised in the original works~\cite{Ira07,AGIK09} and revisited in~\cite{HNN13}, where the authors suggested that a transition to computational tractability might occur at some intermediate local dimension.
There is some reason to suspect that qubits might be special. Indeed, Bravyi~\cite{Bra06} showed that quantum 2-SAT, the problem of deciding whether a collection of two-qubit projectors has a common zero-energy state, can be solved in polynomial time even on arbitrary interaction graphs.

Previous constructions encode a quantum computation in the internal states of each particle, using some levels to store quantum data and others to control the computation. As observed by Aharonov et al.~\cite{AGIK09}, reducing the local dimension to two would therefore likely require new techniques. Indeed, while an eight-level particle can be represented by three qubits, doing so turns a nearest-neighbor interaction into a six-qubit interaction. Standard perturbative gadgets for reducing locality~\cite{KKR06,OT08} rely on interaction graphs that cannot be accommodated on a line.

\subsection{Our results}
We resolve this question by proving that the Local Hamiltonian problem on a chain of qubits is $\mathsf{QMA}$-complete, even when restricted to XYZ interactions and local fields.
We give a direct reduction from the eight-level Local Hamiltonian problem~\cite{HNN13}. Our reduction applies to arbitrary nearest-neighbor interactions and makes no assumptions about how a computation is encoded in the original Hamiltonian. Moreover, for each chain length, all two-qubit couplings and all local fields except the $Z$ fields on a prescribed subset of qubits can be fixed independently of the input instance.
We first recall the general problem.

\begin{definition}[1D Local Hamiltonian problem]\label{def:LH}
Let $K=\sum_{i=1}^{n-1} K_i$ be a nearest-neighbor Hamiltonian on a chain of $n\ge 2$ qudits of local dimension $d$, with $\lVert K_i\rVert\le \poly(n)$. The matrix entries have rational real and imaginary parts. All numbers are specified using polynomially many bits. Given $K$ and rational thresholds $a<b$ with $b-a\ge 1/\poly(n)$, decide between the following:
\begin{itemize}
  \item \emph{YES:} $\lmin(K)\le a$.
  \item \emph{NO:} $\lmin(K)\ge b$.
\end{itemize}
\end{definition}
Hallgren, Nagaj and Narayanaswami~\cite{HNN13} proved that this problem is $\mathsf{QMA}$-complete for $d=8$.
We consider the case $d=2$ and restrict the Hamiltonian on $N$ qubits to the form
\begin{equation}\label{eq:HXYZ}
  H_{\mathrm{XYZ}}
  = \sum_{j=1}^{N-1} \sum_{\alpha=x,y,z} J_j^\alpha \, \sigma_j^\alpha \sigma_{j+1}^\alpha
  + \sum_{j=1}^N \sum_{\alpha=x,y,z} h_j^\alpha \, \sigma_j^\alpha,
\end{equation}
where $(\sigma^x,\sigma^y,\sigma^z)=(X,Y,Z)$. The couplings $J_j^\alpha$ and local fields $h_j^\alpha$ are polynomially bounded rationals.

\begin{theorem}\label{thm:QMA}
The Local Hamiltonian problem on a chain of qubits is $\mathsf{QMA}$-complete, even when restricted to XYZ interactions and local fields.
\end{theorem}

We prove $\mathsf{QMA}$-hardness using the following reduction from eight-level chains.

\begin{lemma}[Reduction]\label{lem:red}
Let $K$ be as in Definition~\ref{def:LH} with $d=8$ and $\lVert K_i\rVert\le 1$. For any rational $0<\delta\le 1$, we can construct in polynomial time an XYZ chain $H_{\mathrm{XYZ}}$ on $N=O(n)$ qubits and a scalar $c$ such that
\begin{equation}\label{eq:red}
  \bigl\lvert \lmin(H_{\mathrm{XYZ}}) + c - \lmin(K) \bigr\rvert < \frac{\delta}{4}.
\end{equation}
The coefficients of $H_{\mathrm{XYZ}}$ and the shift $c$ are polynomially bounded in $n$ and $\delta^{-1}$.
\end{lemma}

\begin{figure}[ht]
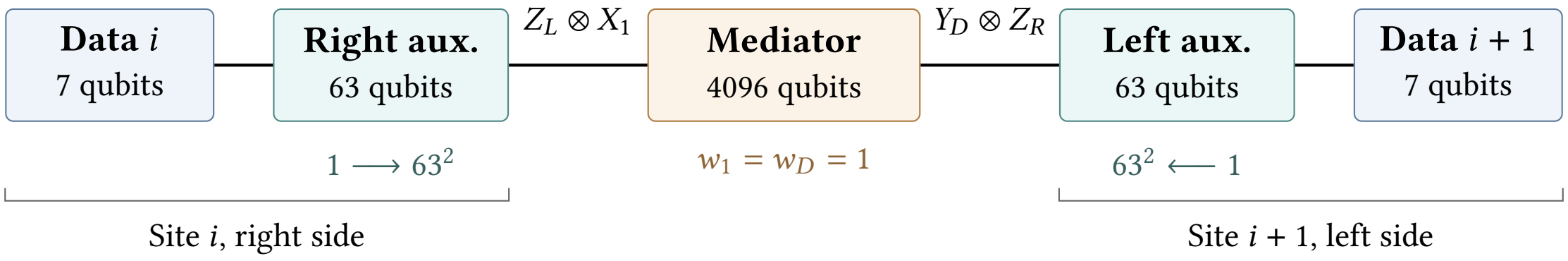

  \centering
  \edgediagram
  \caption{Qubit blocks for edge $e=(i,i+1)$ before rotating the Pauli axes. The auxiliary weights increase away from each data block. The operators $Z_L$ and $Z_R$ act on the qubits immediately to the left and right of the mediator.}
  \label{fig:edge}
\end{figure}

The reduction replaces each eight-level qudit by a data block of seven qubits. Between each pair of neighboring data blocks, we insert a $4096$-qubit mediator flanked by two $63$-qubit auxiliary blocks, as shown in Figure~\ref{fig:edge}. The total number of qubits is
\begin{equation}
  N = 7n + (2 \cdot 63 + 4096)(n - 1) = 4229n - 4222.
\end{equation}
\enlargethispage{0.5\baselineskip}
In the proof of Theorem~\ref{thm:QMA}, we take $\delta=1/n$, so the bounds in Lemma~\ref{lem:red} are polynomial in $N$.

\ifdefined\Uw
  \let\TOmainbodyEnd\relax
\else
  \documentclass[11pt,a4paper]{article}
  \usepackage[T1]{fontenc}
  \usepackage[utf8]{inputenc}
  \usepackage{amsmath,amsthm,mathtools}
  \usepackage{libertine}
  \usepackage[libertine]{newtxmath}
  \usepackage[margin=1.0in,headheight=14pt]{geometry}
  \usepackage{microtype}
  \usepackage{tikz}
  \usetikzlibrary{positioning}
  \definecolor{datafill}{RGB}{238,244,250}
  \definecolor{databorder}{RGB}{96,125,155}
  \definecolor{auxfill}{RGB}{235,247,246}
  \definecolor{auxborder}{RGB}{78,136,133}
  \definecolor{medfill}{RGB}{252,243,232}
  \definecolor{medborder}{RGB}{176,125,68}
  \DeclareMathOperator{\Herm}{Herm}
  \DeclareMathOperator{\diag}{diag}
  \newcommand{\C}{\mathbb{C}}
  \newcommand{\bd}{\boldsymbol{d}}
  \newlabel{sec:blocks}{{3}{}}
  \newlabel{sec:site}{{4}{}}
  \newlabel{sec:med}{{5}{}}
  \newlabel{sec:energy}{{6}{}}
  \newlabel{sec:decision}{{7}{}}
  \newcommand{\TOmainbodyEnd}{\end{document}}
  \begin{document}
  \setcounter{secnumdepth}{0}
  \raggedbottom
\fi

\subsection{Technical overview}\label{sec:overview}
\subsubsection*{General idea}
An eight-level qudit can be encoded in three qubits. Under this encoding, however, an arbitrary interaction $K_e=K_i$ between two neighboring qudits can act on all six qubits, whereas only one pair of neighboring qubits connects the two blocks.

Our starting observation is that two commuting operators need not commute after compression (see Section \ref{sec:notation} for a formal definition) to a subspace. This suggests that, with a suitable encoding, even a diagonal Hamiltonian could reproduce an arbitrary two-qudit interaction.

In the first step, we construct such an encoding. The resulting diagonal Hamiltonian can still involve many-qubit interactions. In the second step, we introduce additional qubits to reproduce this Hamiltonian using only nearest-neighbor interactions and local fields. For a fixed chain length $n$ and target precision $\delta$, only the local $Z$ fields on these additional qubits and an additive scalar depend on the input interaction.
Each step requires solving a linear system. The main challenge is to construct encodings that guarantee a solution for every $K_e$ while respecting the geometry of the chain.

\begin{figure}[ht]
  \centering
  \begin{tikzpicture}[
    node distance=0.62cm,
    block/.style={rounded corners=2pt, draw, align=center, font=\small,
      minimum width=2.28cm, minimum height=1.05cm, inner xsep=5pt},
    data/.style={block, draw=databorder, fill=datafill},
    aux/.style={block, draw=auxborder, fill=auxfill},
    med/.style={block, draw=medborder, fill=medfill, minimum width=2.58cm}
  ]
    \node[data] (di) {\textbf{Data $i$}\\{\footnotesize 7 qubits}};
    \node[aux, right=of di] (al) {\textbf{Auxiliary}\\{\footnotesize 63 qubits}};
    \node[med, right=of al] (m) {\textbf{Mediator}\\{\footnotesize 4096 qubits}};
    \node[aux, right=of m] (ar) {\textbf{Auxiliary}\\{\footnotesize 63 qubits}};
    \node[data, right=of ar] (dj) {\textbf{Data $i+1$}\\{\footnotesize 7 qubits}};
    \draw[semithick] (di) -- (al) (al) -- (m) (m) -- (ar) (ar) -- (dj);
  \end{tikzpicture}
  \caption{The five blocks for an edge $e=(i,i+1)$. The diagonal Hamiltonian of Step~1 acts on the two auxiliaries. Step~2 realizes it using local fields on the mediator.}
  \label{fig:overview-edge}
\end{figure}
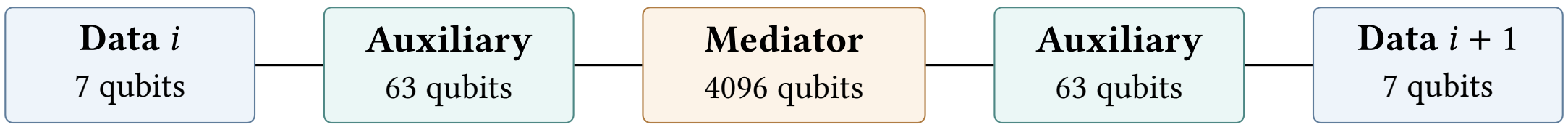

\subsubsection*{Step 1: From a two-qudit interaction to a diagonal Hamiltonian}
We represent each eight-level qudit in the symmetric subspace of a seven-qubit \emph{data block}. Between every two neighboring data blocks, we introduce two \emph{auxiliary blocks} and couple each to the adjacent data block. We choose these couplings so that a diagonal Hamiltonian acting only on the two auxiliaries can reproduce any interaction between the corresponding qudits. Let $W_i$ denote the resulting encoding of qudit $i$ into its data and auxiliary blocks.

An arbitrary two-qudit interaction $K_e$ is a $64\times64$ Hermitian matrix with $4096$ independent real parameters. To reproduce any such interaction with a fixed encoding, our diagonal Hamiltonian must therefore have at least $4096$ independently adjustable diagonal entries.

To achieve this, we use two auxiliary blocks of $63$ qubits each. In Section~\ref{sec:blocks} we construct the Hamiltonian of each block so that its ground space has one basis state $\lvert k\rangle$ for each possible number $k=0,\dots,63$ of ones, which we call the \emph{occupation} of the block. The two auxiliaries thus provide $64^2=4096$ joint occupation states $\lvert k,l\rangle$. Choosing a diagonal entry $g_{kl}$ for each of these states gives us exactly as many free parameters as $K_e$ has.

Let $\Pi_k=\lvert k\rangle\langle k\rvert$ denote the projector onto occupation $k$ in the ground space of an auxiliary block. For an edge $e=(i,i+1)$, write $\Pi_{kl}=\Pi_k\otimes\Pi_l$ and $W=W_i\otimes W_{i+1}$. We seek a diagonal Hamiltonian $\Gamma_e$ whose compression reproduces $K_e$.
\[
  \Gamma_e=\sum_{k,l}g_{kl}\,\Pi_{kl},
  \qquad
  K_e=W^\dagger\Gamma_e W=\sum_{k,l}g_{kl}\,W^\dagger\Pi_{kl}W.
\]
Each diagonal entry $g_{kl}$ is the energy of the state $\lvert k,l\rangle$ under $\Gamma_e$. Since $W$ is fixed, each matrix entry of $K_e$ is a linear combination of these energies with known coefficients. This gives our first linear system of $4096$ real equations in $4096$ unknowns.

This system has a unique solution for every $K_e$ precisely when the matrices $W^\dagger\Pi_{kl}W$ form a basis of the Hermitian operators on two qudits. Since these matrices are tensor products, it suffices to choose each $W_i$ so that the compressed occupation projectors $W_i^\dagger\Pi_k W_i$ form a basis of $\Herm(\C^8)$, the space of Hermitian operators on a single qudit.

\subsubsection*{\textit{Constructing the basis}}
For simplicity, consider a site with one auxiliary. Suppose we could choose an encoding of the form
\[
  \varphi\longmapsto
  \sum_{k=0}^{63}B_k\varphi\otimes\lvert k\rangle.
\]
Since $\Pi_k$ selects only the $k$th term in the sum, its compression gives $B_k^\dagger B_k$. We would therefore like to choose the $B_k$ so that these $64$ matrices form a basis.

In a nearest-neighbor chain, the two blocks can interact only through the pair of qubits at their shared boundary. Since every bit string with $k$ ones has positive amplitude in $\lvert k\rangle$, flipping the auxiliary qubit at the boundary couples every pair of consecutive occupation levels. We can therefore use the same nearest-neighbor interaction to impose a recurrence for all $k<63$. Specifically, we construct a penalty Hamiltonian such that, before normalization,
\[
  B_0=I,\qquad B_{k+1}\propto AB_k
  \qquad\Longrightarrow\qquad
  B_k=\alpha_k A^k,
\]
where $A$ is a fixed operator on the data block and the $\alpha_k$ are nonzero scalars.

Surprisingly, even with this restriction, we can choose $A$ so that the $64$ matrices $N_k=(A^\dagger)^k A^k$ form a basis. Indeed, writing $A r_j=\lambda_j r_j$, we have
\[
  \langle r_i,N_k r_j\rangle
  =\langle r_i,r_j\rangle\,(\overline{\lambda_i}\lambda_j)^k.
\]
We choose $A$ so that its eigenvectors have nonzero pairwise overlaps and all $64$ products $\overline{\lambda_i}\lambda_j$ are distinct. Taking a linear combination of the $N_k$ thus amounts, up to the nonzero overlaps, to evaluating a polynomial of degree at most $63$ at $64$ distinct points. The resulting Vandermonde matrix is invertible, establishing the linear independence of $N_0,\dots,N_{63}$.
In Section~\ref{sec:site}, we construct such an $A$ and prove that the first linear system has a unique solution for every interaction $K_e$.

\subsubsection*{Step 2: From a diagonal Hamiltonian to a nearest-neighbor qubit Hamiltonian}
The diagonal Hamiltonian $\Gamma_e$ has the $4096$ joint occupation states $\lvert k,l\rangle$ as eigenstates, with corresponding eigenvalues $g_{kl}$. A single nearest-neighbor interaction between the two auxiliaries cannot reproduce $4096$ independently chosen energies. We therefore introduce a block of $4096$ qubits, the \emph{mediator}, between the two auxiliaries and use its local fields to supply the required degrees of freedom.
We couple the mediator to both auxiliaries so that each pair of occupations $(k,l)$ determines a mediator state $\lvert\phi_{kl}\rangle$. The resulting encoding is
\[
  W_{c,e}\lvert k,l\rangle=\lvert k,l\rangle\otimes\lvert\phi_{kl}\rangle.
\]

Our goal is to reproduce $\Gamma_e$ using only local $Z$ fields on the mediator and an additive scalar. Writing $Z_r$ for the compressed Pauli $Z$ operator on mediator qubit $r$, we seek
\[
  O_g=c_e I+\sum_{r=1}^{4096}h_r Z_r
  \quad\text{such that}\quad
  W_{c,e}^\dagger(I_{\mathrm{aux}}\otimes O_g)W_{c,e}=\Gamma_e.
\]

Since $W_{c,e}$ preserves the auxiliary occupations, the compressed operator is diagonal in the occupation basis. Matching its diagonal entries with those of $\Gamma_e$ gives our second linear system
\[
  c_e+\sum_{r=1}^{4096}h_r\langle\phi_{kl}\rvert Z_r\lvert\phi_{kl}\rangle=g_{kl}.
\]
The energies $g_{kl}$ are known from Step~1. The unknowns are the field strengths $h_r$ and the scalar $c_e$.

\subsubsection*{\textit{Encoding the auxiliary occupations}}
In Step~1, the recurrence for the auxiliary amplitudes generated successive powers of the operator $A$ on the data block. We use the same recurrence for the mediator. Since $Z$ preserves occupation and each auxiliary has a single ground state at each occupation, fixing $(k,l)$ reduces the two compressed $Z$ operators to a pair of numbers. We combine them into a complex number $z_{kl}$ that takes the place of $A$. Before normalization, the mediator state takes the form
\[
  \lvert\phi_{kl}\rangle\propto
  \sum_{r=0}^{4096}\lambda_r z_{kl}^r\lvert r\rangle,
\]
where the coefficients $\lambda_r$ are determined by the mediator weights and are independent of $k$ and $l$.

The local $Z$ fields and the additive scalar assign an energy $d_r$ to each mediator occupation $r$. Since $O_g=\diag(\bd)$ in the occupation basis, with $\bd=(d_0,\dots,d_{4096})$, its expectation in $\lvert\phi_{kl}\rangle$ is a weighted average of these energies.
\[
  \langle\phi_{kl}\rvert O_g\lvert\phi_{kl}\rangle
  =\frac{\sum_{r=0}^{4096}d_r\lvert\lambda_r\rvert^2 \lvert z_{kl}\rvert^{2r}}
        {\sum_{r=0}^{4096}\lvert\lambda_r\rvert^2 \lvert z_{kl}\rvert^{2r}}.
\]
We want this expression to equal $g_{kl}$ for every pair $(k,l)$. Since the denominator is known, this amounts to prescribing the values of the polynomial in the numerator at the $4096$ points $\lvert z_{kl}\rvert^2$. Thus, our second linear system is a polynomial interpolation problem.
In Section~\ref{sec:med} we choose the couplings so that the $4096$ interpolation points $\lvert z_{kl}\rvert^2$ are distinct. The same Vandermonde argument that established linear independence in Step~1 now lets us interpolate arbitrary values at these points with a polynomial of degree at most $4095$.

If all mediator weights were equal, all single-qubit $Z$ operators would have identical compressions. We therefore choose distinct weights except at the two endpoints, which have equal weights so that both auxiliaries contribute to the same recurrence. Together with the additive scalar, the local fields then allow us to choose the first $4096$ coefficients freely. The remaining coefficient is determined by the others. We show in Section~\ref{sec:med} that the resulting linear system is nevertheless invertible.

\subsubsection*{Controlling the ground energy}
The two compressions recover the original interactions exactly on the encoded subspace. We introduce penalty Hamiltonians to prevent states outside this subspace from lowering the ground energy. However, our penalties also assign a small residual energy to encoded states, which increases with the penalty strength.

This residual energy arises because the recurrence in Step~1 stops at the highest occupation. We suppress it by choosing weak couplings, making high occupations increasingly unlikely. The energies $g_{kl}$ can become very large because they must compensate for small occupation probabilities at both endpoints of an edge. States outside the encoded subspace can exploit large negative energies by occupying the corresponding levels with high probability. Preventing this requires stronger penalties. With equal couplings at both endpoints, our bound on the residual energy is then too large.

In Section~\ref{sec:energy} we exploit the fact that every edge connects an odd site to an even site. We choose weaker couplings on the odd sites. This suppresses the probability of finding their auxiliaries at the highest occupation level, allowing us to use stronger penalties while keeping the residual energy small. Compressing the odd sites first cancels one of the two large factors in the bound on $\lvert g_{kl}\rvert$ on every edge. The remaining interactions are therefore smaller, and weaker penalties suffice on the even sites.

Using a refinement of the projection lemma, we show that the resulting ground-energy error is inverse-polynomially small. Finally, Section~\ref{sec:decision} puts the Hamiltonian in XYZ form by local changes of basis and completes the reduction.

\TOmainbodyEnd

\subsection{Further results and open questions}

Our proof of Theorem~\ref{thm:QMA} uses two-qubit couplings of widely varying strengths. We have since shown that the problem remains $\mathsf{QMA}$-complete even when all nonzero couplings have the same strength.

\begin{theorem}[proof deferred]\label{thm:fixed-exchange}
The Local Hamiltonian problem on a chain of qubits remains $\mathsf{QMA}$-complete for a fixed period-$13$ pattern of XYZ interactions in which every nonzero coupling equals $-1$ and every local field has Euclidean norm less than $2$. Moreover, for each chain length, only the $Z$ fields at sites $1,14,27,\ldots$ need to depend on the input instance.
\end{theorem}

Theorem~\ref{thm:fixed-exchange} follows from a further polynomial-time reduction from an XYZ chain of $n$ qubits to a chain of $13n-10$ qubits, which preserves an inverse-polynomial promise gap. We have formalized this reduction in Lean~4. The formalization is available on \href{https://github.com/DorianRudolph/The-local-Hamiltonian-problem-on-a-line-of-qubits-is-QMA-complete}{GitHub}. A detailed account of the construction and its proof is in preparation.

\paragraph{Open questions.}
A natural question is whether the period can be reduced to one. In particular, is the Local Hamiltonian problem $\mathsf{QMA}$-complete for a chain of qubits with identical nearest-neighbor Heisenberg interactions and arbitrary local fields?

One may further ask whether hardness persists under full translational invariance. Gottesman and Irani~\cite{GI09} showed that the Local Hamiltonian problem on translationally invariant chains is $\mathsf{QMA}_{\mathrm{EXP}}$-complete when the only input is the chain length, given in binary. Bausch, Cubitt and Ozols~\cite{BCO17} subsequently showed that $42$ levels per particle suffice if the interaction is allowed to depend on the chain length through a fixed polynomial. Can the local dimension be reduced to two?

\paragraph{AI use disclosure.}
The constructions and proofs presented in this work were generated by AI systems, primarily OpenAI's GPT-6~Astra and GPT-6.2~Astra. After obtaining an initial solution, we iteratively prompted the models to simplify the construction. We also used generative AI extensively in preparing the Lean formalization and drafting the manuscript. OpenAI's GPT-6.3~Astra and Google's Gemini~4 Carbon and Gemini~4 Neon were used primarily to check the proofs and review the manuscript. The authors reviewed the mathematical arguments and guided several rounds of substantial revision of the manuscript. The authors take full responsibility for the correctness and content of this work.

\subsection{Organization of the paper}
Section~\ref{sec:prelim} fixes notation and states the Projection Lemma (Lemma~\ref{lem:proj}), which Section~\ref{sec:energy} uses to control the ground energy of the full construction.
Section~\ref{sec:blocks} introduces the weighted qubit blocks from which every data, auxiliary and mediator block is built, together with the compressed local operators used in all later sections.
Section~\ref{sec:site} encodes each qudit so that its auxiliary occupations are informationally complete, which turns each interaction $K_e$ into a diagonal table $\Gamma_e$ on two facing auxiliaries (Proposition~\ref{prop:table}).
Section~\ref{sec:med} realizes diagonal table $\Gamma_e$ with single-qubit $Z$ fields on a mediator between these auxiliaries (Proposition~\ref{prop:readout}), so that the mediator fields compress exactly to $K_e$.
Section~\ref{sec:energy} combines these encodings into one qubit Hamiltonian and applies the Projection Lemma in four stages to bound its ground-energy error (Proposition~\ref{prop:energy}).
Section~\ref{sec:decision} puts this Hamiltonian in XYZ form with polynomial-time computable coefficients, proving Lemma~\ref{lem:red} and hence Theorem~\ref{thm:QMA}.
Appendix~\ref{app:nu} proves the positivity of the mediator correction used in Section~\ref{sec:med}. To help understand the construction, the diagram of \Cref{fig:edge} is repeated throughout as needed.

\section{Preliminaries}\label{sec:prelim}

\subsection{Notation and definitions}\label{sec:notation}

\paragraph{Vectors and operators.}
For a vector $\bx$, $\lVert\bx\rVert=\sqrt{\langle\bx,\bx\rangle}$ denotes the Euclidean norm. For an operator $O$, $\lVert O\rVert=\max_{\lVert\bx\rVert=1}\lVert O\bx\rVert$ denotes the operator norm, i.e., the largest singular value of $O$. For a real vector or table $g$, $\lVert g\rVert_\infty$ denotes the largest absolute value of its entries. The Euclidean distance from a vector $\bx$ to a subspace $S$ is $\dist(\bx,S):=\min_{\bz\in S}\lVert\bx-\bz\rVert$.

We write $\ker O$ and $\im O$ for the kernel and image of $O$, respectively. The real vector space of Hermitian operators on $\mathcal{H}$ is $\Herm(\mathcal{H})$. For $A,B\in\Herm(\mathcal{H})$, we write $A\succeq B$, if $A-B$ is positive semidefinite, i.e., $\langle\bx,A\bx\rangle\ge\langle\bx,B\bx\rangle$ for all $\bx\in\mathcal{H}$. We write $\diag(d_0,\dots,d_q)$ for the diagonal matrix with the given entries, and $\Sym^q(\C^2)$ for the symmetric subspace of $(\C^2)^{\otimes q}$, i.e., the vectors invariant under all permutations of the $q$ qubits.

\paragraph{Hamiltonians and compressions.}
For a Hermitian operator $H$, $\lmin(H)$ denotes its smallest eigenvalue, called the \emph{ground energy}. The corresponding eigenspace is the \emph{ground space}. If $H\succeq0$ has a nontrivial kernel, its \emph{(spectral) gap} is its smallest nonzero eigenvalue. An \emph{isometry} is a linear map $W:\mathcal{H}_0\to\mathcal{H}$ with $W^\dagger W=I$, so that $WW^\dagger$ is the orthogonal projector onto $\im W$. The \emph{compression} of an operator $O$ on $\mathcal{H}$ under $W$ is the operator $W^\dagger OW$ on $\mathcal{H}_0$. We also say that $O$ \emph{compresses to} $W^\dagger OW$.

\paragraph{Qubits.}
We write $X,Y,Z$ for the Pauli matrices, with $Z\lvert0\rangle=\lvert0\rangle$ and $Z\lvert1\rangle=-\lvert1\rangle$. A subscript on an operator indicates the qubits on which it acts, as in $X_j$ or $\lvert\chi\rangle\langle\chi\rvert_{j,j+1}$, with the identity on all other qubits understood. A \emph{local field} is a real linear combination of single-qubit Pauli operators.

\paragraph{Scalars and asymptotics.}
We write $\ii$ for the imaginary unit, $\overline{z}$ for the complex conjugate of a scalar $z$, and $\N=\{0,1,2,\dots\}$. We write $\poly(n)$ for a quantity bounded by a polynomial in $n$. Unless stated otherwise, $C>0$ denotes a universal constant whose value may change from one occurrence to the next, and the constants hidden in $O(\cdot)$ and $\Theta(\cdot)$ are also universal.

\subsection{The Projection Lemma}\label{sec:proj-lemma}

We now state the version of the Projection Lemma that we use to compare ground energies under compression throughout Section~\ref{sec:energy}. Specifically, the Projection Lemma of Kempe, Kitaev and Regev~\cite[Lemma~3.1]{KKR06} relates the ground energy of a Hamiltonian to that of its compression to a chosen subspace. A sufficiently large penalty on the orthogonal complement forces low-energy states to lie close to the chosen subspace.

We need two refinements. We allow the penalty to have a small residual energy on the chosen subspace. We also sharpen the error bound by estimating how strongly the perturbation couples this subspace to its orthogonal complement.

\begin{lemma}[Projection Lemma]\label{lem:proj}
Let $W:\mathcal{H}_0\to\mathcal{H}$ be an isometry and set $P=WW^\dagger$ and $Q=I-P$. Let $H=\Delta S+V$, where $S$ and $V$ are Hermitian operators on $\mathcal{H}$ and $\Delta>0$. The compression of $V$ to $\im W$ is $W^\dagger V W$ on $\mathcal{H}_0$. Suppose that
\begin{equation}
  S\succeq\gamma Q, \qquad \Delta\gamma>2\lVert V\rVert
\end{equation}
for some $\gamma>0$. Define
\begin{equation}
  E = \lmin(W^\dagger V W), \qquad
  b_* = \lVert QVP\rVert, \qquad
  \rho = \lVert W^\dagger S W\rVert.
\end{equation}
Then
\begin{equation}\label{eq:proj}
  E - \frac{b_*^2}{\Delta\gamma - 2\lVert V\rVert}
  \;\le\; \lmin(H)
  \;\le\; E + \Delta\rho.
\end{equation}
\end{lemma}

\begin{proof}
For the upper bound, choose a unit eigenvector $u \in \mathcal{H}_0$ of $W^\dagger V W$ with eigenvalue $E$. Since $W$ is an isometry, $W u$ is a unit vector in $\mathcal{H}$, so
\begin{equation}
  \lmin(H)
  \le \langle W u, H W u\rangle
  = \Delta \langle u, W^\dagger S W u\rangle + \langle u, W^\dagger V W u\rangle
  \le \Delta\rho + E.
\end{equation}

For the lower bound, let $M=\lVert V\rVert$ and decompose a unit vector $\psi=P\psi+Q\psi$. Set $x=\lVert Q\psi\rVert$, so that $\lVert P\psi\rVert^2=1-x^2$. The penalty contributes at least $\Delta\gamma x^2$ since $S\succeq\gamma Q$. The three terms in $\langle\psi,V\psi\rangle$ satisfy
\begin{align}
  \langle P\psi,V P\psi\rangle
    &= \langle W^\dagger\psi,(W^\dagger V W)W^\dagger\psi\rangle \ge E(1-x^2),\\
  \langle Q\psi,V Q\psi\rangle
    &\ge -M x^2,\\
  2\operatorname{Re}\langle Q\psi,V P\psi\rangle
    &\ge -2\lVert QVP\rVert\,\lVert Q\psi\rVert\,\lVert P\psi\rVert
    \ge -2b_*x.
\end{align}
Only the off-diagonal block $QVP$ enters the cross term, which explains the numerator in~\eqref{eq:proj}. Combining the estimates and using $E\le M$, we obtain
\begin{align}
  \langle\psi,H\psi\rangle
    &\ge E+(\Delta\gamma-2M)x^2-2b_*x\nonumber\\
    &\ge E-\frac{b_*^2}{\Delta\gamma-2M},
\end{align}
where the last inequality follows by completing the square. Minimizing over all unit vectors proves the lower bound.
\end{proof}

\section{The basic building block: Weighted qubit blocks}\label{sec:blocks}

\begin{figure}[!ht]
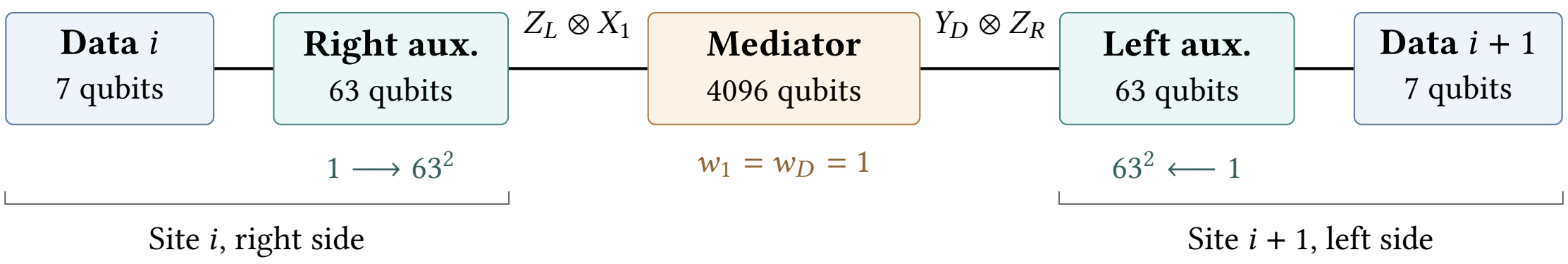

  \centering
  \edgediagram
\vspace{-4mm}
  \caption{Reproduction of \Cref{fig:edge} for convenience. This section defines the basic Hamiltonian $\Hw$ we use throughout this paper to set up each of the logical/encoded spaces corresponding to the Data, Auxiliary, and Mediator blocks above. If a block consists of $q$ qubits, the logical space created (i.e. the ground space of $\Hw$) is of dimension $q+1$. For example, the Data blocks each consist of $q=7$ qubits, and $\Hw$ on such blocks will encode an $8$-dimensional logical space.}
\end{figure}

We begin with the elementary building block of the construction, \emph{weighted qubit blocks}, which refer to the colored rectangles above. Each such block of $q$ qubits will encode a $(q+1)$-dimensional system in the ground space of a nearest-neighbor Hamiltonian. There are three types of blocks, \emph{data}, \emph{auxiliary}, and \emph{mediator}, and this Hamiltonian for each is constructed in the same way, varying only the number of qubits and the weights assigned to them. We first describe the blocks and their ground spaces (Section~\ref{sec:block-ground}), and then the action of local operators on these ground spaces (Section~\ref{sec:local-ops}). 

\subsection{Blocks and their ground spaces}\label{sec:block-ground}\label{sec:weighted-blocks}

A central idea in this work is the notion of \emph{occupation number}, defined shortly. We wish to design the block Hamiltonian so that its ground space has one basis state for each occupation number $k\in\set{0,\dots,q}$.
For this, consider a block of $q\ge 2$ consecutive qubits with real weights $w_1,\dots,w_q\ge 1$. We define the \emph{weighted block Hamiltonian}
\begin{equation}\label{eq:Hw}
  \Hw = \sum_{j=1}^{q-1} \lvert \chi_j\rangle\langle \chi_j\rvert_{j,j+1}, \qquad
  \lvert \chi_j\rangle = \frac{\sqrt{w_j}\lvert 01\rangle - \sqrt{w_{j+1}}\lvert 10\rangle}{\sqrt{w_j + w_{j+1}}}.
\end{equation}
To see that $\Hw$ has the required XYZ form up to additive scalar, expand each term in the Pauli basis:
\begin{equation}\label{eq:Hw-pauli}
\begin{aligned}
  \lvert\chi_j\rangle\langle\chi_j\rvert_{j,j+1}
  &= \frac{I-Z_jZ_{j+1}}{4}
  + \frac{w_j-w_{j+1}}{4(w_j+w_{j+1})}(Z_j-Z_{j+1})
   - \frac{\sqrt{w_j w_{j+1}}}{2(w_j+w_{j+1})}(X_jX_{j+1}+Y_jY_{j+1}).
\end{aligned}
\end{equation}
For $B\subseteq\{1,\dots,q\}$, let $\lvert B\rangle$ denote the computational basis state with ones precisely at the positions in $B$. Its \emph{occupation number} is its Hamming weight $\lvert B\rvert$.

To normalize the ground states, we use the elementary symmetric polynomials $e_k\colon\R^q\to\R$ in the weights, defined for any $k\in\N$ as
\begin{equation}\label{eq:ek}
  \ekw{k}=\sum_{\lvert B\rvert=k}\prod_{j\in B}w_j,
\end{equation}
with the conventions $\ekw{0}=1$ and $\ekw{k}=0$ for $k\notin\{0,\dots,q\}$. For example, $\ekw{2}=\sum_{1\le i<j\le q}w_iw_j$. Define also the isometry $\Uw : \C^{q+1} \to (\C^2)^{\otimes q}$ by
\begin{equation}\label{eq:Uw}
  \Uw \lvert k\rangle
  = \frac{1}{\sqrt{\ekw{k}}} \sum_{\lvert B\rvert = k} \left(\prod_{j\in B} \sqrt{w_j}\right) \lvert B\rangle
  \qquad (0 \le k \le q),
\end{equation}
which can be viewed as a ``state embedding'' of $e_k$, with $\Uw$ as the corresponding change of basis. 
Note that when all weights $w_i=1$, each $\Uw\lvert k\rangle$ is a \emph{Dicke state}, meaning the uniform superposition of all computational basis states with Hamming weight/occupation number $k$. For example, the Dicke state for occupation number $k=2$ with $q=3$ is $\frac{1}{\sqrt3}\bigl(\lvert110\rangle+\lvert101\rangle+\lvert011\rangle\bigr)$.

With these definitions in place, we can characterize the ground space of $\Hw$ by adapting an argument of Bravyi and Gosset~\cite[Proposition~2]{BG15}.

\begin{lemma}[Ground space and spectral gap of $\Hw$]\label{lem:block}
The Hamiltonian $\Hw$ has a $(q+1)$-dimensional ground space
$\ker \Hw=\im \Uw$, and spectral gap $\gamma_{\bw}$ satisfying
\begin{equation}
  \gamma_{\bw} \ge \left[4\binom{q}{2}^{\!2}\displaystyle\prod_{j=1}^q w_j\right]^{-1}.
\end{equation}
\end{lemma}

\begin{proof}
\textit{Ground space.}
Let $S_j$ swap qubits $j$ and $j+1$. For unit weights, each term in~\eqref{eq:Hw} projects onto the antisymmetric two-qubit subspace, and so $\Hw$ equals
\begin{equation}\label{eq:Hsym}
  \Hsym:=\sum_{j=1}^{q-1}\frac{I-S_j}{2}.
\end{equation}
A vector has zero energy precisely when every adjacent swap fixes it. Since adjacent swaps generate all permutations, $\ker \Hsym=\Sym^q(\C^2)$.

For general weights, consider the invertible diagonal map
\begin{equation}
  \Lambda=\bigotimes_{j=1}^q
  \begin{pmatrix}1&0\\0&\sqrt{w_j}\end{pmatrix}.
\end{equation}
The factors of $\Lambda$ acting on qubits $j$ and $j+1$ fix $\lvert00\rangle$, rescale $\lvert11\rangle$, and map $\lvert01\rangle+\lvert10\rangle$ to
$\sqrt{w_{j+1}}\lvert01\rangle+\sqrt{w_j}\lvert10\rangle$.
These three images span the orthogonal complement of $\lvert\chi_j\rangle$. Thus $\Lambda$ maps the kernel of each term in $\Hsym$ onto the kernel of the corresponding term in $\Hw$. Since $\Lambda$ is invertible, it also maps the intersection of these kernels onto $\ker \Hw$. Applying $\Lambda$ to the $q+1$ Dicke states and normalizing gives exactly the vectors in~\eqref{eq:Uw}. Hence
\begin{equation}
  \ker \Hw=\Lambda\bigl(\Sym^q(\C^2)\bigr)=\im \Uw.
\end{equation}

\smallskip\noindent\textit{Spectral gap.}
We begin with the unit weight case. Let $R=\binom{q}{2}$. Note that every permutation $\pi$ of the $q$ qubits is a product of $r\le R$ \emph{adjacent} swaps. Writing $U_\pi=S_{j_1}\cdots S_{j_r}$, where each $S_{j_i}$ swaps qubits $j_i$ and $j_i+1$ (the indices $j_i$ may repeat and the swaps are applied in this order), one may write via telescoping sum
\begin{equation}
  I-U_\pi=\sum_{k=1}^r S_{j_1}\cdots S_{j_{k-1}}(I-S_{j_k}).
\end{equation}
Each product of swaps is unitary, and for any $\bx\in(\C^2)^{\otimes q}$, $\lVert(I-S_j)\bx\rVert^2=2\langle \bx,(I-S_j)\bx\rangle\le 4\langle \bx,\Hsym \bx\rangle$. The triangle inequality therefore gives
\begin{equation}
  \lVert(I-U_\pi)\bx\rVert\le 2R\sqrt{\langle \bx,\Hsym \bx\rangle}.
\end{equation}
Averaging over all permutations gives the orthogonal projector
$P_{\mathrm{sym}}=\frac{1}{q!}\sum_{\pi}U_\pi$ onto the symmetric subspace. Thus for every $\bx$,
\begin{equation}
  \dist\bigl(\bx,\Sym^q(\C^2)\bigr)
  =\lVert(I-P_{\mathrm{sym}})\bx\rVert
  \le 2R\sqrt{\langle \bx,\Hsym \bx\rangle}.
\end{equation}
For $\bx$ orthogonal to the symmetric subspace, the left-hand side is $\lVert \bx\rVert$, giving a gap of at least $1/(4R^2)$.

We now move on to the general weight case. Applying the two factors of $\Lambda$ on qubits $j$ and $j+1$ to $\lvert\chi_j\rangle$ gives
$\sqrt{w_jw_{j+1}/(w_j+w_{j+1})}\,(\lvert01\rangle-\lvert10\rangle)$. Grouping the remaining qubits together, we obtain
\begin{equation}
  \Lambda\lvert\chi_j\rangle\langle\chi_j\rvert_{j,j+1}\Lambda
  =\frac{2w_jw_{j+1}}{w_j+w_{j+1}}\,
    \frac{I-S_j}{2}\otimes
    \bigotimes_{i\notin\{j,j+1\}}\diag(1,w_i).
\end{equation}
Since all weights are at least $1$, the prefactor is at least $1$ and each diagonal factor dominates the identity. Summing over $j$ gives $\Lambda \Hw\Lambda\succeq \Hsym$.

Let $\by\perp\ker \Hw$ and set $\bx=\Lambda^{-1}\by$. The map $\Lambda$ need not preserve orthogonality, so we use the distance estimate above. For every symmetric vector $\bz$, $\Lambda \bz\in\ker \Hw$ and $\lVert \by-\Lambda \bz\rVert\le\lVert\Lambda\rVert\,\lVert \bx-\bz\rVert$. Taking the infimum over $\bz$ gives
\begin{equation}
\begin{aligned}
  \lVert \by\rVert
  &=\dist(\by,\ker \Hw)
  \le \lVert\Lambda\rVert\,\dist\bigl(\bx,\Sym^q(\C^2)\bigr)\\
  &\le 2R\lVert\Lambda\rVert\sqrt{\langle \bx,\Hsym \bx\rangle}
  \le 2R\left(\prod_{j=1}^q w_j\right)^{1/2}\sqrt{\langle \by,\Hw \by\rangle}.
\end{aligned}
\end{equation}
Squaring gives the claimed lower bound on $\gamma_{\bw}$.
\end{proof}

\subsection{Action of local operators on the ground spaces}\label{sec:local-ops}

Having designed our block Hamiltonian $\Hw$, we next wish to understand how operators on the physical space effectively act on the encoded occupation space. Here, it will suffice to consider only single-qubit fields at the physical level. 

We begin with diagonal operators, which we use to assign energies to occupation levels in Sections~\ref{sec:site} and~\ref{sec:med}. Consider the single-qubit operator
\begin{equation}
  n_j=\frac{I-Z_j}{2}=\lvert 1\rangle\langle 1\rvert_j.
\end{equation}
Since $n_j$ preserves occupation number and each occupation sector contains a single ground state, the compression of $n_j$ is diagonal. Its $k$th entry is the probability that qubit $j$ is occupied in $\Uw\lvert k\rangle$ (where recall from~\eqref{eq:Uw} that $\Uw\lvert k\rangle=\ekw{k}^{-1/2}\sum_{\lvert B\rvert=k}\bigl(\prod_{i\in B}\sqrt{w_i}\bigr)\lvert B\rangle$, i.e. $\Uw$ maps each $\lvert k\rangle$ to the ground state of $\Hw$ with occupation number $k$), as we now formalize. Let $\bw_{\setminus j}$ denote the weight vector $    \bw$ with $w_j$ removed. Then,
\begin{equation}\label{eq:pjk-derivation}
  \langle k\rvert\Uw^\dagger n_j\Uw\lvert k\rangle
  =\bigl\lVert n_j\Uw\lvert k\rangle\bigr\rVert^2
  =\frac{1}{\ekw{k}}\sum_{\substack{\lvert B\rvert=k\\ j\in B}}\,\prod_{i\in B}w_i
  =\frac{w_j e_{k-1}(\bw_{\setminus j})}{\ekw{k}},
\end{equation}
where the last equality follows by writing $B=\{j\}\cup B'$ with $\lvert B'\rvert=k-1$ and $j\notin B'$. We thus obtain the compression of $n_j$,
\begin{equation}\label{eq:pjk}
  \Uw^\dagger n_j \Uw = \diag(p_{j,0}, \dots, p_{j,q}), \quad\text{where}\quad
  p_{j,k} = \frac{w_j  e_{k-1}(\bw_{\setminus j})}{\ekw{k}}.
\end{equation}
We further call a real diagonal $\bd=(d_0,\dots,d_q)$ \emph{attainable} if there are $b_0,\dots,b_q\in\R$ such that
\begin{equation}\label{eq:attainable}
  \diag(\bd)=\Uw^\dagger\left(b_0 I+\sum_{j=1}^q b_j n_j\right)\Uw.
\end{equation}
Equivalently, we can set single-qubit $Z$ fields on the physical space to simulate $\diag(\bd)$ in the compressed space (up to an additive scalar).

We next move to off-diagonal operators, i.e. ``raising/lowering operators''. These allow us to transition between consecutive occupation levels, and in particular will be used to link auxiliary blocks to data blocks. Consider the single-qubit \emph{lowering operator}
\begin{equation}
  \lvert 0\rangle\langle 1\rvert_j=\frac{X_j+\ii Y_j}{2},
\end{equation}
which decreases the occupation number by one. We focus on the two endpoints $j\in\set{1,q}$ of the block, since only these qubits interact with neighboring blocks.

We have now defined all operators we wish to analyze at the compressed level. The following lemma combines the properties we will need moving forward. We remark the proof technique (particularly the encoding of diagonals into polynomials as in Equation~\eqref{eq:Pd}) will play an important role moving forward.
\begin{lemma}[Compressed local operators]\label{lem:local-ops}
The following hold for the weighted block Hamiltonian $\Hw$.
\begin{enumerate}[label=(\alph*),nosep,topsep=4pt]
  \item \textbf{Diagonal operators.} If the weights in $\bw$ are pairwise distinct, every real diagonal operator $\diag(d_0,\dots,d_q)$ on the occupation space is attainable (in the sense of Equation~\eqref{eq:attainable}).
  \item \textbf{Lowering operators.} For any endpoint $j\in\set{1,q}$ with $w_j=1$,
  \begin{equation}\label{eq:Fw}
    \Uw^\dagger(\lvert 0\rangle\langle 1\rvert_j)\Uw
    = F_{\bw} := \sum_{r=0}^{q-1} f_r \lvert r\rangle\langle r+1\rvert,
    \quad\text{where}\quad
    f_r := \frac{e_r(\bw_{\setminus j})}{\sqrt{\ekw{r}\,\ekw{r+1}}} > 0.
  \end{equation}
  \item \textbf{Pauli operators.} For any endpoint $j\in\set{1,q}$ with $w_j=1$,
  \begin{equation}\label{eq:XY-compressed}
    \Uw^\dagger X_j \Uw=F_{\bw}+F_{\bw}^\dagger,\qquad
    \Uw^\dagger Y_j \Uw=\ii(F_{\bw}^\dagger-F_{\bw}).
  \end{equation}
  Moreover, for every qubit $j\in\set{1,\dots,q}$ and arbitrary weights, $\Uw^\dagger Z_j\Uw=I-2\diag(p_{j,0},\dots,p_{j,q})$ with $p_{j,k}$ as in~\eqref{eq:pjk}.
\end{enumerate}
\end{lemma}
\noindent Note (b) says something crucial --- by acting only on an endpoint $j\in\set{1,q}$ of the physical space, we effect a \emph{global} lowering operation in the $(q+1)$-dimensional ground space of $\Hw$. 
\begin{proof}
\textit{(a) Diagonal operators.}
The key idea is to encode the rescaled entries $\ekw{k}d_k$ as the coefficients of the degree-$q$ polynomial
\begin{equation}\label{eq:Pd}
  P_{\bd}(x):=\sum_{k=0}^q \ekw{k}d_k x^k.
\end{equation}
(The insertion of $\ekw{k}$ will later serve to  cancel the denominator in~\eqref{eq:pjk}.) Since $\ekw{k}>0$ for $0\le k\le q$, the map $\bd\mapsto P_{\bd}$ is a linear isomorphism from $\R^{q+1}$ onto the space of real polynomials of degree at most $q$. Under this map, the identity (i.e. $(1,\ldots, 1)$) and the compression of $n_j$ correspond, respectively, to
\begin{equation}
\begin{aligned}
  P(x)&=\sum_{k=0}^q \ekw{k}x^k=\prod_{i=1}^q(1+w_i x),\\
  P_j(x)&=\sum_{k=1}^q w_j e_{k-1}(\bw_{\setminus j})x^k
         =w_jx\prod_{i\ne j}(1+w_i x).
\end{aligned}
\end{equation}
Thus $\bd=(d_0,\dots,d_q)$ is attainable exactly when $P_{\bd}$ lies in the span of $P,P_1,\dots,P_q$.

Suppose the weights are pairwise distinct and $b_0P+\sum_{j=1}^q b_jP_j=0$. Evaluating at $x=0$ gives $b_0=0$. At $x=-1/w_j$, every polynomial in the sum vanishes except $P_j$, so $b_j=0$ for each $j$. These $q+1$ polynomials therefore form a basis, and every diagonal is attainable. The map from $\bd$ to $(b_0,\dots,b_q)$ is linear and has rational entries whenever the weights are rational.

\smallskip\noindent\textit{(b) Lowering operators.}
For $j\notin A$, the operator $\lvert0\rangle\langle1\rvert_j$ maps $\lvert A\cup\{j\}\rangle$ to $\lvert A\rangle$ and annihilates $\lvert A\rangle$. Thus the compressed operator lowers the occupation by one. Using~\eqref{eq:Uw} and $w_j=1$, we obtain
\begin{equation}
\begin{aligned}
  \langle r\rvert \Uw^\dagger(\lvert0\rangle\langle1\rvert_j)\Uw\lvert r+1\rangle
  &=\frac{1}{\sqrt{\ekw{r}\ekw{r+1}}}
    \sum_{\substack{\lvert A\rvert=r\\j\notin A}}\prod_{i\in A}w_i=\frac{e_r(\bw_{\setminus j})}{\sqrt{\ekw{r}\ekw{r+1}}}=f_r.
\end{aligned}
\end{equation}
This proves~\eqref{eq:Fw}.

\smallskip\noindent\textit{(c) Pauli operators.}
Since $X_j=\lvert0\rangle\langle1\rvert_j+\lvert1\rangle\langle0\rvert_j$ and $Y_j=\ii(\lvert1\rangle\langle0\rvert_j-\lvert0\rangle\langle1\rvert_j)$, combining~\eqref{eq:Fw} with its adjoint gives~\eqref{eq:XY-compressed}. The claim for $Z_j$ follows from $Z_j=I-2n_j$, $\Uw^\dagger\Uw=I$ and~\eqref{eq:pjk}.
\end{proof}

\section{Encoding a quantum interaction by a diagonal table}\label{sec:site}

\begin{figure}[!ht]
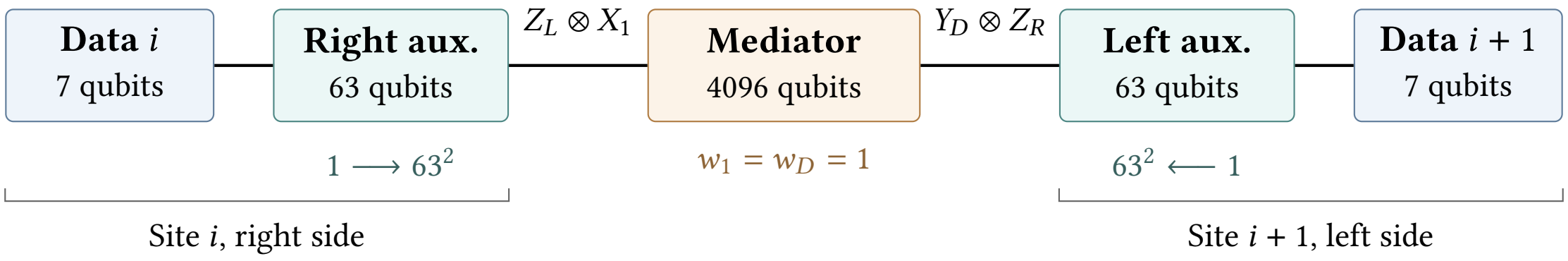

  \centering
  \edgediagram
\vspace{-4mm}
  \caption{Reproduction of \Cref{fig:edge} for convenience. This section focuses on the data and auxiliary blocks. Mediator blocks are discussed in \Cref{sec:med}.}
  \label{fig:4}
\end{figure}

With our weighted block Hamiltonian $\Hw$ from \Cref{sec:blocks} in hand, we can set up the logical space corresponding to each block/rectangle in \Cref{fig:4}. Intuitively, each data block's $8$-dimensional logical space will encode a $d=8$ qudit's Hilbert space in the QMA-hard 1D instance we are reducing from. The next step is to simulate arbitrary interactions between neighboring qudits. To do so, for each data block $i$, we attach a \emph{left} and \emph{right} auxiliary block. (The leftmost qudit gets only a right auxiliary block, the rightmost qudit only a left auxiliary block.) Each data block $i$, paired with its auxiliary sites, is jointly called \emph{site $i$}. As depicted in \Cref{fig:4}, the \emph{right side} (resp. \emph{left side}) of a site is data block $i$ and its right auxiliary (resp. left auxiliary block).

The idea now is to choose the encoding so that measuring the occupation number of either auxiliary block effectively applies an informationally complete measurement on the original qudit, i.e., one whose POVM elements span $\Herm(\C^8)$. Since this space has real dimension $64$, we use auxiliary blocks of $63$ qubits, so that the ground space of $\Hw$ has dimension $64$, i.e. $64$ occupation levels.

\subsection{Moment matrix basis on the data block}\label{sec:moments}

We first construct a matrix basis of $\Herm(\C^8)$ by essentially powering a single operator $A$ on the data block. Namely, in our encoding, increasing the auxiliary occupation by one applies $A$ to the data state, up to a scalar. Thus, the amplitude at occupation $k$ involves $A^k$, while the corresponding probability involves the $k$th moment $N_k=(A^\dagger)^k A^k$. We want the first $64$ moments to form a real basis of $\Herm(\C^8)$ (\Cref{lem:moments}). 

To begin, we define $A$. We set each data block to consist of seven qubits of weight $1$. Let $\Udata : \C^8 \to (\C^2)^{\otimes 7}$ be the isometry in~\eqref{eq:Uw} for these weights. By symmetry, for any $\sigma \in \{X, Y, Z\}$ and every data block qubit $j \in \{1, \dots, 7\}$, compressing each Pauli operator via $\Udata$ yields (note the $j$ refers not to which Pauli we apply, but where said Pauli is applied)
\begin{equation}
  \overline{\sigma}
  := \Udata^\dagger \sigma_j \Udata
  = \Udata^\dagger \left(\frac{1}{7}\sum_{b=1}^7 \sigma_b\right) \Udata.
\end{equation}
With this in hand, we define $A$ via
\begin{equation}\label{eq:A-def}
  u = \frac{5}{4}, \qquad v = \frac{3}{4}, \qquad
  A = (2 + \ii)I + u\overline{X} + \ii v\overline{Y}, \qquad
  N_k = (A^\dagger)^k A^k.
\end{equation}
We now claim these moment matrices form the desired basis.

\begin{lemma}[Moment basis]\label{lem:moments}
  The moment matrices $N_0, \dots, N_{63}$ in~\eqref{eq:A-def} form a real basis of $\Herm(\C^8)$.
\end{lemma}

\begin{proof}
The single-qubit matrix $u X + \ii v Y = \begin{psmallmatrix} 0 & 2 \\ 1/2 & 0 \end{psmallmatrix}$ has eigenvectors $b_\pm = (2, \pm 1)^{\mathsf{T}}$ with eigenvalues $\pm 1$. For $0 \le j \le 7$, let $r_j \in \C^8$ be the vector whose image under $\Udata$ is the symmetrization of $b_-^{\otimes j} \otimes b_+^{\otimes(7-j)}$. Each factor $b_+$ contributes $+1$ to the sum over qubits and each $b_-$ contributes $-1$. Thus, by~\eqref{eq:A-def},
\begin{equation}
  A r_j = \lambda_j r_j, \qquad
  \lambda_j = 2+\ii+\frac{(7-j)-j}{7} = 3-\frac{2j}{7}+\ii.
\end{equation}
The single-qubit inner products satisfy
\begin{equation}
  \langle b_+,b_+\rangle=\langle b_-,b_-\rangle=5,\qquad
  \langle b_+,b_-\rangle=\langle b_-,b_+\rangle=3.
\end{equation}
Expanding the symmetrizations, we see that $\langle r_j,r_l\rangle$ is an average of products of these positive numbers. Hence $\langle r_j,r_l\rangle>0$ for every $j,l$.

Suppose $\sum_{k=0}^{63}\alpha_k N_k=0$ and let $\mathcal{P}(z)=\sum_{k=0}^{63}\alpha_k z^k$. Then
\begin{equation}
  0 = \langle r_j, \Bigl(\sum_{k=0}^{63} \alpha_k N_k\Bigr) r_l\rangle
    = \langle r_j,r_l\rangle\,\mathcal{P}(\overline{\lambda_j}\lambda_l).
\end{equation}
Thus every product $\overline{\lambda_j}\lambda_l$ is a root of $\mathcal{P}$.

These $64$ products are pairwise distinct. Indeed, writing $x_j=3-2j/7>0$, we have
\begin{equation}
  \overline{\lambda_j}\lambda_l=(1+x_jx_l)+\ii(x_j-x_l).
\end{equation}
The real and imaginary parts determine $x_jx_l$ and $x_j-x_l$, respectively. Since $x_j,x_l>0$, we also know $x_j+x_l=\sqrt{(x_j-x_l)^2+4x_jx_l}$. This determines $x_j$ and $x_l$, hence the ordered pair $(j,l)$.

Since $\mathcal{P}$ has degree at most $63$ and $64$ distinct roots, it vanishes identically. Thus the $N_k$ are linearly independent and, since $\dim_\R\Herm(\C^8)=64$, form a real basis.
\end{proof}

\subsection{Site encoding and penalty Hamiltonian}\label{sec:site-encoding}

Our goal now is for the \emph{occupation projectors} $\lvert k\rangle\langle k\rvert$ for $0\le k\le 63$, which act on the occupation space $\C^{64}$ of an auxiliary block (identified with the ground space of the block via $\Uw$), to reproduce the moment basis of Lemma~\ref{lem:moments}. \\\vspace{-1mm}

\noindent\emph{An endpoint site.} Consider first an endpoint of the chain, meaning where a data block couples to a single auxiliary block. For a logical state $\varphi\in\C^8$, the idea is now to ``smear'' (more accurately, entangle) $\varphi$ across the data and auxiliary blocks via some unnormalized encoding of the form
\begin{equation}\label{eq:T-ansatz}
  T\varphi=\sum_{k=0}^{63}\alpha_k A^k\varphi\otimes\lvert k\rangle,
  \qquad \alpha_k\ne 0,
\end{equation}
where the $\alpha_k$ remain to be chosen. The projector $\Pi_k=I\otimes\lvert k\rangle\langle k\rvert$, which acts on $\C^8\otimes\C^{64}$, selects just the $k$th term, so
\begin{equation}
  T^\dagger\Pi_k T=\lvert\alpha_k\rvert^2(A^\dagger)^k A^k
  =\lvert\alpha_k\rvert^2N_k.
\end{equation}
Thus, before normalization, compressing each occupation projector $\Pi_k$ gives a nonzero multiple of the $k$th moment, $N_k$.

To generate the powers of $A$, we couple the data block to the nearest qubit of the auxiliary block. Number the $m=63$ auxiliary qubits starting at the data block and assign weights $w_j=j^2$ for $1\le j\le m$. Since these weights are distinct, local $Z$ fields and a scalar can realize any diagonal operator on the auxiliary by Lemma~\ref{lem:local-ops}(a). The first qubit has weight one, so its lowering operator compresses to $F=F_{\bw}$ by Lemma~\ref{lem:local-ops}(b).

Write $\Psi=\sum_{k=0}^m\psi_k\otimes\lvert k\rangle$. To generate successive powers of $A$, we want $\psi_{k+1}$ to be proportional to $A\psi_k$. Recalling that we defined $F=\sum_{k=0}^{m-1}f_k\lvert k\rangle\langle k+1\rvert$ (see Equation~\eqref{eq:Fw}) to lower the auxiliary occupation by one, we consider the penalty $B(t)^\dagger B(t)$, where $B(t)=F+tA$ for $0<t\le 1$, with $F$ acting on the auxiliary block and $A$ on the data block. Collecting the terms at each occupation $k$ and using that the $\lvert k\rangle$ are orthonormal, we have
\begin{equation}\label{eq:BPsi}
\begin{aligned}
  B(t)\Psi&=\sum_{k=0}^{m-1}\bigl(f_k\psi_{k+1}+tA\psi_k\bigr)\otimes\lvert k\rangle+tA\psi_m\otimes\lvert m\rangle,\\
  \lVert B(t)\Psi\rVert^2&=\sum_{k=0}^{m-1}\lVert f_k\psi_{k+1}+tA\psi_k\rVert^2+\lVert tA\psi_m\rVert^2.
\end{aligned}
\end{equation}
To keep the energy penalty $\lVert B(t)\Psi\rVert^2$ small, we choose the components $\psi_k$ of $\Psi$ (which will take the form $\psi_k=\alpha_k A^k\varphi$) so that the contributions from $F$ and $tA$ cancel at each occupation $k<m$. This gives the recurrence
\begin{equation}
  f_k\psi_{k+1}+tA\psi_k=0
  \quad\Longleftrightarrow\quad
  \psi_{k+1}=-\frac{t}{f_k}A\psi_k
  \qquad (0\le k<m).
\end{equation}
Starting from $\psi_0=\varphi$, we obtain $\psi_k=(-t)^k A^k\varphi/(f_0\cdots f_{k-1})$. For a general block of $q$ qubits, define
\begin{equation}\label{eq:cr}
  c_0(\bw)=1,\qquad c_r(\bw)=\prod_{a=0}^{r-1}f_a^2\qquad (1\le r\le q),
\end{equation}
where the $f_a$ are given by~\eqref{eq:Fw}. For the auxiliary weights, write $c_k=c_k(\bw)$. The recurrence therefore gives the desired encoding with $\alpha_k=(-t)^k/\sqrt{c_k}$.

At the highest occupation $m$, the last component of $B(t)\Psi$ is $tA\psi_m$. Since $A$ is invertible, requiring this component to vanish as well would force $\Psi=0$. For unit $\varphi$, we have $\|\psi_m\|=O(t^m)$, so this component contributes only $O(t^{2m+2})$ to the penalty. For the spectral-gap analysis, we also consider a truncated penalty obtained by omitting the contribution $\lVert tA\psi_m\rVert^2$ from $\lVert B(t)\Psi\rVert^2$. This completes our discussion of endpoint sites.\\\vspace{-1mm}

\noindent\emph{Interior sites.} While an endpoint site has one auxiliary block ($d=1$), an interior site has two ($d=2$), one on each side. We now generalize our definitions from before to apply to both interior and endpoint sites. Fix an arbitrary site. For $a\in\set{1,\dots,d}$ and $0\le k\le m$, let $F_a$ and $\Pi_{a,k}=(\lvert k\rangle\langle k\rvert)_a$ act on auxiliary $a$. We define the site penalty $S_d(t)$ and the \emph{truncated penalty}\footnote{The operator $L_d(t)$ is used only in the analysis and does not appear in the final Hamiltonian. It is needed because $S_d(t)$ has trivial kernel, as the component of $B_a(t)\Psi$ at the highest occupation cannot vanish together with the others unless $\Psi=0$.} $L_d(t)$ by
\begin{equation}\label{eq:Sd-Ld}
  B_a(t) = F_a + tA, \qquad
  S_d(t) = \sum_{a=1}^d B_a(t)^\dagger B_a(t), \qquad
  L_d(t) = \sum_{a=1}^d B_a(t)^\dagger (I - \Pi_{a,m}) B_a(t).
\end{equation}
Since both auxiliaries couple to the data block through the same operator $A$, the power of $A$ depends only on the total occupation $\lvert\mathbf{k}\rvert=\sum_{a=1}^d k_a$. For $\mathbf{k}=(k_1,\dots,k_d)$, the resulting unnormalized encoding is
\begin{equation}\label{eq:Td}
  T_d(t)\varphi
  = \sum_{\mathbf{k} \in \{0,\dots,m\}^d} \frac{(-t)^{\lvert\mathbf{k}\rvert}}{\sqrt{\prod_{a=1}^d c_{k_a}}} A^{\lvert\mathbf{k}\rvert}\varphi \otimes \lvert\mathbf{k}\rangle.
\end{equation}
Note the map $T_d(t)$ need not preserve inner products, and its image is the kernel of the truncated penalty $L_d(t)$, as we show below. To obtain an \emph{isometry} onto this subspace, set
\begin{equation}
  G_d(t)=T_d(t)^\dagger T_d(t),\qquad
  W_d(t)=T_d(t)G_d(t)^{-1/2}.
\end{equation}
The $\mathbf{k}=\mathbf{0}$ term in~\eqref{eq:Td} is $\varphi\otimes\lvert\mathbf{0}\rangle$, so $G_d(t)\succeq I$ and the inverse square root exists. By construction, $W_d(t)^\dagger W_d(t)=I$. Up to qubit ordering, the full site encoding is
\begin{equation}
  \underbrace{\C^8}_{\text{logical site}}
  \xrightarrow{\; W_d(t) \;}
  \underbrace{\C^8 \otimes (\C^{64})^{\otimes d}}_{\text{occupation spaces}}
  \xrightarrow{\; \Udata \otimes \Uw^{\otimes d} \;}
  \underbrace{(\C^2)^{\otimes(7 + 63d)}}_{\text{physical qubits}}.
\end{equation}

Before stating and proving \Cref{lem:site}, we set some final notation. By Lemma~\ref{lem:block}, we can use $\Uw$ to identify the ground space of each block with its occupation space. For an operator $M$ on the occupation spaces, we write $\widetilde{M}$ for a qubit Hamiltonian that compresses to $M$ on the block ground spaces.
We now give a qubit realization of the site penalty $S_d(t)$ and the bounds needed for the Projection Lemma.

\begin{lemma}[Site penalty and encoding]\label{lem:site}
For $d\in\{1,2\}$ and $0<t\le 1$, the site penalty $S_d(t)$ admits a qubit realization $\widetilde S_d(t)$ consisting of a scalar, single-qubit fields, and nearest-neighbor $XX$ and $YY$ couplings. For some constant $\gamma_{\mathrm{site}}>0$ and all sufficiently small $t>0$,
\begin{equation}\label{eq:site-bounds}
  S_d(t)\succeq\gamma_{\mathrm{site}}\bigl(I-W_d(t)W_d(t)^\dagger\bigr),\qquad
  W_d(t)^\dagger S_d(t)W_d(t)\preceq Ct^{128}I.
\end{equation}
\end{lemma}

\begin{proof}
Since $A$ and $F_a$ act on different blocks,
\begin{equation}
  B_a(t)^\dagger B_a(t)
  = F_a^\dagger F_a + t(A F_a^\dagger + A^\dagger F_a) + t^2 A^\dagger A.
\end{equation}
Each of the operators on the right hand side can be realized as follows. First, since the weights $w_j=j^2$ are distinct, Lemma~\ref{lem:local-ops}(a) lets us realize $F_a^\dagger F_a=\diag(0,f_0^2,\dots,f_{m-1}^2)$. Let $j$ and $b$ be the adjacent qubits of the data and auxiliary blocks, respectively. Next, the term
\begin{equation}\label{eq:site-contact}
  t(u X_j X_b + v Y_j Y_b + 2 X_b + Y_b)
\end{equation}
compresses to $t(A F_a^\dagger + A^\dagger F_a)$ by Lemma~\ref{lem:local-ops}(c). Finally, the averaged Pauli operators $\frac{1}{7}\sum_{b=1}^7\sigma_b$ commute with all permutations of the data qubits and therefore preserve the symmetric subspace. By permutation symmetry and the identity $[\overline X,\overline Y]=2\ii\overline Z/7$, we have
\begin{align}
  \overline{\sigma}^2 &= \frac{1}{7}I + \frac{6}{7} \Udata^\dagger \sigma_1 \sigma_2 \Udata, \label{eq:sigma-sq} \\
  A^\dagger A &= 5I + 4u\overline{X} + 2v\overline{Y} + u^2\overline{X}^2 + v^2\overline{Y}^2 - \frac{2uv}{7}\overline{Z}. \label{eq:AdagA}
\end{align}
Thus, for each auxiliary $a$, realizing $t^2A^\dagger A$ requires only one nearest-neighbor interaction in the data block, namely $\frac{6}{7}t^2(u^2X_1X_2+v^2Y_1Y_2)$, together with local fields and a scalar. The sum of the absolute values of the coefficients of $\widetilde S_d(t)$, and hence its norm, is uniformly bounded for $0<t\le 1$. Outside the block ground spaces, $\widetilde S_d(t)$ need not be positive. This completes the qubit realization $\widetilde S_d(t)$.

As for the claims of \Cref{eq:site-bounds}, by construction, $L_d(t)W_d(t)=0$. At $t=0$, $L_d(0)=\sum_a F_a^\dagger F_a$ has an eight-dimensional kernel and gap $\min_r f_r^2>0$. By continuity, the ninth smallest eigenvalue of $L_d(t)$ remains at least $\gamma_{\mathrm{site}}>0$ for small $t$. Hence $\ker L_d(t)=\im W_d(t)$. Using $\Pi_{a,m}B_a(t)=tA\Pi_{a,m}$, we obtain
\begin{equation}
  S_d(t)-L_d(t)=t^2\sum_{a=1}^d A^\dagger A\,\Pi_{a,m}\succeq 0,
\end{equation}
which proves the first bound in~\eqref{eq:site-bounds}.

Every term of~\eqref{eq:Td} with $k_a=k$ contains a factor $t^k$. Since $\lVert G_d(t)^{-1/2}\rVert\le 1$, we have $\lVert\Pi_{a,k}W_d(t)\rVert\le Ct^k$. Now $L_d(t)W_d(t)=0$, so
\begin{equation}
  \lVert W_d(t)^\dagger S_d(t)W_d(t)\rVert
  \le t^2\lVert A\rVert^2\sum_a\lVert\Pi_{a,m}W_d(t)\rVert^2
  \le Ct^{2m+2}=Ct^{128}.
\end{equation}
This yields the second bound in~\eqref{eq:site-bounds}.
\end{proof}

\subsection{The diagonal table for a two-qudit interaction}\label{sec:table}

We now define a positive operator-valued measure (POVM) $\set{M_{a,k}}_{k=0}^m$ acting on the logical space $\C^8$ via auxiliary $a$, i.e. $M_{a,k}\succeq 0$ and $\sum_{k=0}^m M_{a,k}=I$. To do so, for each auxiliary $a$, we compress its occupation projectors to the encoded subspace and write
\begin{equation}\label{eq:Mak}
  M_{a,k}=W_d(t)^\dagger\Pi_{a,k}W_d(t),\qquad 0\le k\le m.
\end{equation}
Since $W_d(t)$ maps the logical space $\C^8$ into the space $\C^8\otimes(\C^{64})^{\otimes d}$ on which $\Pi_{a,k}$ acts, each $M_{a,k}$ is a Hermitian operator on $\C^8$. The POVM properties hold since the $\Pi_{a,k}$ are projectors summing to $I$ and $W_d(t)$ is an isometry. Operationally, if we encode a logical state $\varphi\in\C^8$ as $W_d(t)\varphi$ and measure the occupation of auxiliary $a$, we obtain outcome $k$ with probability $\langle\varphi,M_{a,k}\varphi\rangle$. 

To compare these operators with the matrix moment basis of Lemma~\ref{lem:moments}, we remove the scalar factors $t^{2k}/c_k$ arising from~\eqref{eq:Td} and define
\begin{equation}
  \widehat M_{a,k}=c_k t^{-2k}M_{a,k}.
\end{equation}
At site $i$ with $d_i$ auxiliary blocks, write $W_i = W_{d_i}(t_i)$. For edge $e=(i,i+1)$, set $K_e=K_i$, where recall $K_i$ is the interaction term in the input qudit Hamiltonian between qudits $i$ and $i+1$. Write $\Pi_{i,k},\Pi_{i+1,l}$ for the occupation projectors of the two auxiliaries facing each other across $e$ and $M_{i,k},M_{i+1,l}$ for their compressions. We seek a real table $(g_{kl})$ such that the diagonal operator
\begin{equation}\label{eq:Gamma-e}
  \Gamma_e = \sum_{k,l=0}^{63} g_{kl}\, \Pi_{i,k} \otimes \Pi_{i+1,l}
\end{equation}
compresses to $K_e$. In other words, the effective Hamiltonian induced by $\Gamma_e$ is the desired original interaction $K_e$, even though $\Gamma_e$ is diagonal! Specifically, we will show that for small $t>0$, each occupation POVM is informationally complete~\cite{DPS05}, which makes this representation possible and unique.

\begin{proposition}[Exact edge table]\label{prop:table}
For sufficiently small $t_i,t_{i+1}>0$, every interaction $K_e\in\Herm(\C^8\otimes\C^8)$ admits a unique real table $(g_{kl})_{k,l=0}^m$ of coefficients for $\Gamma_e$ in~\eqref{eq:Gamma-e} whose entries depend linearly on $K_e$ and satisfy
  \begin{equation}\label{eq:table}
    (W_i\otimes W_{i+1})^\dagger\Gamma_e(W_i\otimes W_{i+1})=K_e,\qquad
    \lvert g_{kl}\rvert\le C\lVert K_e\rVert t_i^{-2k}t_{i+1}^{-2l}.
  \end{equation}
\end{proposition}

\begin{proof}
For $d\in\{1,2\}$, fixing occupation $k$ on auxiliary $a$ in~\eqref{eq:Td} gives $T_d(t)^\dagger\Pi_{a,k}T_d(t)=(t^{2k}/c_k)N_{d,k}(t)$, where we have defined
\begin{equation}\label{eq:Mhat}
  N_{1,k}(t):=N_k,\qquad
  N_{2,k}(t):=\sum_{l=0}^m\frac{t^{2l}}{c_l}N_{k+l}.
\end{equation}
To see this for $d=2$, take $a=1$ (the case $a=2$ is identical) and let $l,l'$ index the occupation of the other auxiliary. Then~\eqref{eq:Td} gives
\begin{equation}
  T_2(t)^\dagger\Pi_{1,k}T_2(t)
  =\sum_{l,l'=0}^m\frac{(-t)^{2k+l+l'}}{c_k\sqrt{c_l c_{l'}}}\,\langle l\vert l'\rangle\,(A^\dagger)^{k+l}A^{k+l'}
  =\frac{t^{2k}}{c_k}\sum_{l=0}^m\frac{t^{2l}}{c_l}N_{k+l},
\end{equation}
where the cross terms $l\ne l'$ vanish since $\langle l\vert l'\rangle=\delta_{ll'}$. Equations~\eqref{eq:Td} and~\eqref{eq:Mhat} give $G_d(t)=I+O(t^2)$ and $N_{d,k}(t)=N_k+O(t^2)$, so
\begin{equation}
  \widehat M_{a,k}=G_d(t)^{-1/2}N_{d,k}(t)G_d(t)^{-1/2}=N_k+O(t^2).
\end{equation}
Both $\{N_{d,k}(t)\}$ and $\{\widehat M_{a,k}\}$ converge to the basis of Lemma~\ref{lem:moments} as $t\to0$. By continuity of matrix inversion, both are bases for small $t>0$, with uniformly bounded inverses of their coordinate matrices. Rescaling by nonzero factors preserves linear independence, so $\{M_{a,k}\}$ from~\eqref{eq:Mak} is also a real basis of $\Herm(\C^8)$. Thus the occupation POVM is informationally complete. We now use this to give the claimed unique table $(g_{kl})_{k,l=0}^m$ of the proposition.

Namely, taking tensor products of the two rescaled bases gives a real basis of $\Herm(\C^8\otimes\C^8)$. Hence $K_e$ has a unique expansion
\begin{equation}
  K_e=\sum_{k,l=0}^m\widehat g_{kl}\,\widehat M_{i,k}\otimes\widehat M_{i+1,l},
  \qquad \max_{k,l}\lvert\widehat g_{kl}\rvert\le C\lVert K_e\rVert
\end{equation}
where the coefficient bound follows from the uniform bounds on the inverse matrices. Undoing the rescaling gives
\begin{equation}\label{eq:gkl-rescale}
  g_{kl}=\widehat g_{kl}\,c_k c_l\,t_i^{-2k}t_{i+1}^{-2l}.
\end{equation}
These coefficients satisfy the bound in~\eqref{eq:table}. Since $K_e=\sum_{k,l}g_{kl}\,M_{i,k}\otimes M_{i+1,l}$, compressing $\Gamma_e$ recovers $K_e$ exactly.
\end{proof}

\section{Realizing the diagonal table on the chain}\label{sec:med}

\begin{figure}[!ht]
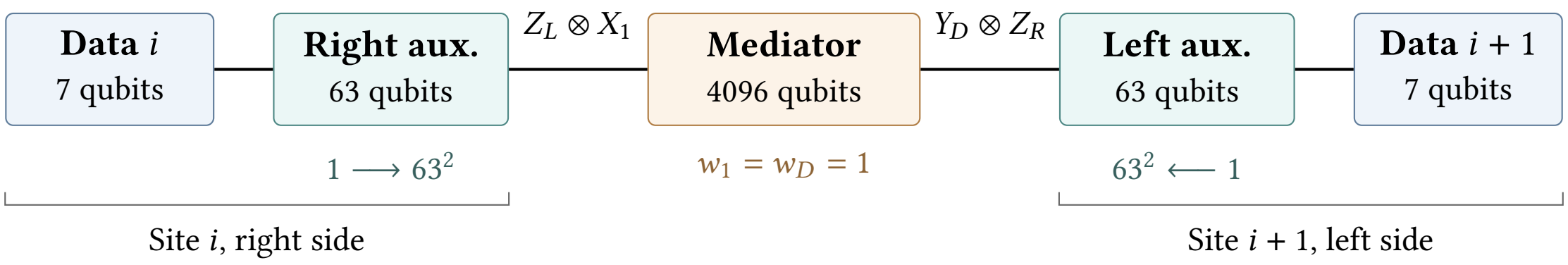

  \centering
  \edgediagram
\vspace{-4mm}
  \caption{Reproduction of \Cref{fig:edge} for convenience. In this section, we finally define the mediator blocks, which allow one to realize the diagonal edge table $\Gamma_e$ of \Cref{prop:table}. The latter, in turn, allows us to simulate an arbitrary $2$-qudit interaction $K_e$ from the input qudit Hamiltonian.} 
  \label{fig:edge5}
\end{figure}

Recall Proposition~\ref{prop:table} expressed any $2$-qudit interaction $K_e$ in the input Hamiltonian as the compression of a diagonal table $\Gamma_e$ on two auxiliaries. This section shows how to realize $\Gamma_e$ on the qubit chain, for which we finally need the mediator blocks. Specifically, to realize $\Gamma_e$, we place a mediator of $D=64^2=4096$ qubits between them (Figure~\ref{fig:edge5}). We assign a mediator state $\lvert\phi_j\rangle$ to each occupation pair $j=(k,l)$ and seek a single operator $O_g$ on the mediator satisfying
\begin{equation}
  \langle\phi_j\rvert O_g\lvert\phi_j\rangle=g_j=g_{kl}\qquad\text{for all }j=(k,l),
\end{equation}
where recall $g_{kl}$ are the entries of the table of \Cref{prop:table}. We realize $O_g$ using only single-qubit $Z$ fields and a scalar.

The mediator encoding is a scalar analogue of the site encoding in Section~\ref{sec:site-encoding}. There, we generated successive powers of $tA$ in the auxiliary amplitudes. Here, we generate successive powers of a complex number $z_j$ in the mediator amplitudes. The resulting occupation probabilities allow us to interpolate the table entries. Specifically, in the limit of small $\lvert z_j\rvert$, this is standard polynomial interpolation: there is a unique real polynomial $p$ of degree at most $D-1$ satisfying $p(\theta_j)=g_j$ at $D$ distinct points $\theta_j\propto\lvert z_j\rvert^2$ (Lemma~\ref{lem:med-prep}), and its $D$ coefficients determine the local $Z$ fields in $O_g$. For small nonzero $\lvert z_j\rvert$, we instead solve a slightly perturbed linear system exactly (Proposition~\ref{prop:readout}).

\subsection{Distinguishing the auxiliary occupations}\label{sec:distinguish}

The table $\Gamma_e$ assigns an independent value $g_{kl}$ to each of the $D=4096$ occupation pairs $j=(k,l)$, so the mediator states $\lvert\phi_j\rangle$ must allow us to tell all pairs apart. In this section, we choose $z_j$ so that each pair is uniquely identified by $\lvert z_j\rvert^2$, the only quantity through which the expected energy under local $Z$ fields on the mediator depends on $j$. To this end, we convert the occupations $k$ and $l$ of the two auxiliaries into positive numbers $a_k$ and $a_l$, which we use (suitably scaled) as the real and imaginary parts of $z_j$. Lemma~\ref{lem:med-prep} then shows that the resulting $4096$ values are distinct.

To begin, following Section~\ref{sec:site-encoding}, we seek unnormalized mediator states of the form (cf.~\eqref{eq:T-ansatz})
\begin{equation}\label{eqn:zr}
  \lvert\widetilde\phi_j\rangle=\sum_{r=0}^D \lambda_r z_j^r\lvert r\rangle\quad\text{for $\lvert r\rangle$ the occupation basis elements of the mediator block},
\end{equation}
where the coefficients $\lambda_r$ are independent of the occupation pair $j=(k,l)$ and remain to be chosen (see Section~\ref{sec:med-encoding}). The occupation probabilities are proportional to $\lvert\lambda_r\rvert^2\lvert z_j\rvert^{2r}$. Pairs with the same $\lvert z_j\rvert^2$ therefore have the same expected energy under any local $Z$ fields. To realize an arbitrary table, all $D$ values of $\lvert z_j\rvert^2$ must be distinct.

The mediator couples to the endpoint qubit $m=63$ of each auxiliary (recall we number the auxiliary qubits so that $m=63$ indexes the one closest to the mediator, regardless of whether we are considering a left or right auxiliary). By Lemma~\ref{lem:local-ops}(c), the compression of $Z_m$ has eigenvalues $1-2p_{m,k}$. At occupations $0$ and $63$ these are $1$ and $-1$, which have the same square. Adding $2I$ makes all eigenvalues positive, so distinct eigenvalues remain distinct after squaring. Thus
\begin{equation}
  \Uw^\dagger(2I+Z_m)\Uw=\diag(a_0,\dots,a_m),\qquad a_k=3-2p_{m,k}\in[1,3].
\end{equation}
Based on these $a_k$ for $j=(k,l)$, we can now define our $z_j$ in \Cref{eqn:zr}. Namely, for $0<\beta,\tau\le 1$, set
\begin{equation}\label{eq:zj}
  z_j:=\tau(a_k+\ii\beta a_l),\qquad \theta_j:=a_k^2+\beta^2 a_l^2,\qquad \eta:=\tau^2.
\end{equation}
The $\theta_j$ above will be our \emph{interpolation points}. We will fix $\beta$ in the proof of Lemma~\ref{lem:med-prep} below as a small constant, and choose $\tau$ in Section~\ref{sec:strengths} (Table~\ref{tab:scales}). In \Cref{eq:zj}, note the factor $\ii$ in $z_j$ eliminates the cross term $a_k a_l$ in $\lvert z_j\rvert^2$, which would otherwise require a direct coupling between the auxiliaries. Thus $\lvert z_j\rvert^2=\eta\theta_j$, and we can vary $\tau$ while keeping the interpolation points $\theta_j$ fixed. 

\begin{lemma}[Distinct interpolation points]\label{lem:med-prep}
The numbers $a_0,\dots,a_{63}$ decrease strictly from $3$ to $1$. For any sufficiently small $\beta>0$, the $4096$ interpolation points $\theta_j$ are distinct.
\end{lemma}

\begin{proof}
Put $b_k = e_k(\bw_{\setminus m}) = e_k(1^2, \dots, 62^2)$ with $b_{-1} = b_{63} = 0$, where $e_k$ is the elementary symmetric polynomial from~\eqref{eq:ek} and $\bw_{\setminus m}$ denotes the auxiliary weights without that of the mediator-facing qubit $m=63$. Since $\ekw{k} = b_k + 63^2 b_{k-1}$ on an auxiliary block,~\eqref{eq:pjk} gives
\begin{equation}
  p_{m,k+1} - p_{m,k} = 63^2 \frac{b_k^2 - b_{k-1} b_{k+1}}{\ekw{k}\, \ekw{k+1}} > 0 \qquad (0 \le k < 63),
\end{equation}
where Newton's inequalities~\cite[Theorem~5.12]{Stanley13} applied to $\prod_{j=1}^{62}(1+j^2x)$ give $b_k^2>b_{k-1}b_{k+1}$ for $1\le k\le61$. The endpoint cases follow from $b_{-1}=b_{63}=0$. Hence $a_k=3-2p_{m,k}$ decreases strictly from $3$ to $1$.

For the second claim of the lemma, consider two distinct occupation pairs $(k,l)$ and $(k',l')$. If $k\ne k'$, their interpolation points are distinct at $\beta=0$ since $a_k^2\ne a_{k'}^2$. By continuity, they remain distinct for sufficiently small $\beta>0$. If $k=k'$, then $l\ne l'$, so the points are distinct for every $\beta>0$. Since there are only finitely many pairs, all interpolation points are distinct for sufficiently small $\beta>0$. Fix any such rational $\beta$. (For instance, $\beta=1/128$ suffices: a direct computation gives $\min_{k\ne k'}\lvert a_k^2-a_{k'}^2\rvert>6\times10^{-4}$, whereas $\beta^2\lvert a_l^2-a_{l'}^2\rvert\le 8\beta^2<5\times10^{-4}$ since $a_l,a_{l'}\in[1,3]$.)
\end{proof}

\subsection{Mediator encoding and penalty Hamiltonian}\label{sec:med-encoding}

Having chosen the $z_j$, we now construct a penalty Hamiltonian that energetically favors the mediator state $\lvert\phi_j\rangle$ whenever the two auxiliaries have occupations $j=(k,l)$. The construction mirrors the site penalties $S_d(t)$ and $L_d(t)$ of Section~\ref{sec:site-encoding}, with $F_c+z_jI$ in place of $F+tA$ for the mediator's lowering operator $F_c$ (here and below, a sub- or superscript $c$ marks quantities associated with the mediator), and the resulting recurrence fixes the coefficients $\lambda_r$ in~\eqref{eqn:zr}. The main difference is that both ends of the mediator have the same weight, so not every mediator diagonal is attainable; we repair this with a correction term at the highest occupation. Lemma~\ref{lem:med} then realizes the penalty on the chain, with an $X$ coupling at one end of the mediator and a $Y$ coupling at the other producing the real and imaginary parts of $z_j$, and gives the bounds needed for the Projection Lemma.

To begin, recall the two auxiliaries couple to opposite ends of the mediator. We choose the mediator weights so that both endpoints induce the same lowering operator $F_c$. We set
\begin{equation}\label{eq:med-weights}
  w_1=w_D=1,\qquad w_r=(4D+r)^2\quad (2\le r\le D-1),
\end{equation}
where $D=64^2=4096$ is the number of mediator qubits, one for each occupation pair $(k,l)$. Since $w_1=w_D$,~\eqref{eq:Fw} gives the same coefficients $f_r$ at both endpoints.

For each pair $j=(k,l)$, the operator $F_c+z_j I$ plays the role of $F+tA$ in Section~\ref{sec:site-encoding}. Setting the first $D$ components of $(F_c+z_j I)\sum_{r=0}^D\alpha_r\lvert r\rangle$ to zero gives
\begin{equation}
  f_r\alpha_{r+1}=-z_j\alpha_r\quad(0\le r<D)
  \qquad\Longrightarrow\qquad
  \alpha_r=\frac{(-z_j)^r}{\sqrt{C_r}}\alpha_0,
\end{equation}
where $C_r=c_r(\bw)$ as in~\eqref{eq:cr}. Taking $\alpha_0=1$ gives the desired unnormalized state with $\lambda_r=(-1)^r/\sqrt{C_r}$. After normalization,
\begin{equation}\label{eq:phij}
  \lvert\phi_j\rangle=\frac{1}{\sqrt{\mathcal N(\eta\theta_j)}}
  \sum_{r=0}^D\frac{(-z_j)^r}{\sqrt{C_r}}\lvert r\rangle,\qquad
  \mathcal N(y)=\sum_{r=0}^D\frac{y^r}{C_r}.
\end{equation}
Write $\Pi_j=\Pi_{i,k}\otimes\Pi_{i+1,l}$ and define the isometry $W_{c,e}\psi=\sum_j\Pi_j\psi\otimes\lvert\phi_j\rangle$, which appends the mediator state $\lvert\phi_j\rangle$ conditioned on the auxiliary occupations $j=(k,l)$. On the occupation spaces, the mediator encoding is thus the map
\begin{equation}\label{eq:Wce}
  \underbrace{\C^{64}\otimes\C^{64}}_{\text{two auxiliaries}}
  \xrightarrow{\; W_{c,e} \;}
  \underbrace{\C^{64}\otimes\C^{64}}_{\text{two auxiliaries}}
  \otimes\underbrace{\C^{4097}}_{\text{mediator}}.
\end{equation}

At this point, the penalty from Section~\ref{sec:site-encoding} requires one adjustment. Because the endpoint weights coincide ($w_1=w_D=1$ by~\eqref{eq:med-weights}), a mediator diagonal $\bd$ is attainable exactly when
\begin{equation}\label{eq:constraint}
  \sum_{r=0}^D (-1)^r \ekw{r}\,d_r=0.
\end{equation}
Let $P_r=\lvert r\rangle\langle r\rvert$. Since $\ekw{D}>0$, we can make $F_c^\dagger F_c$ attainable by adding a unique correction $\nu P_D$ at the highest occupation level $r=D$ of the mediator, i.e.\ the state $\lvert D\rangle$ in which all $D$ mediator qubits are occupied. Appendix~\ref{app:nu} proves~\eqref{eq:constraint} and shows that our choice of weights gives $\nu>0$.

We finally define the mediator penalty and the truncated penalty, analogously to~\eqref{eq:Sd-Ld}, by
\begin{align}
  S_e^c &= \sum_j \Pi_j \otimes S_j^c, \qquad & S_j^c &= (F_c + z_j I)^\dagger(F_c + z_j I) + \nu P_D, \label{eq:Sec} \\
  L_e^c &= \sum_j \Pi_j \otimes L_j^c, \qquad & L_j^c &= (F_c + z_j I)^\dagger(I - P_D)(F_c + z_j I). \nonumber
\end{align}

\begin{lemma}[Mediator penalty and conditional states]\label{lem:med}
For $0<\tau\le 1$, the mediator penalty $S_e^c$ admits a qubit realization $\widetilde S_e^c$ consisting of a scalar, single-qubit fields, and nearest-neighbor interactions. For some constant $\gamma_c>0$ and all sufficiently small $\tau>0$, the isometry $W_{c,e}$ from~\eqref{eq:Wce} satisfies
\begin{equation}\label{eq:med-bounds}
  S_e^c\succeq\gamma_c\bigl(I-W_{c,e}W_{c,e}^\dagger\bigr),\qquad
  W_{c,e}^\dagger S_e^c W_{c,e}\preceq C\tau^{2D}I.
\end{equation}
\end{lemma}

\begin{proof}
For each pair $j=(k,l)$, Lemma~\ref{lem:local-ops}(c) shows that the boundary terms
\begin{equation}\label{eq:med-contacts}
  \tau(2I+Z_L)X_1+\tau\beta Y_D(2I+Z_R)
\end{equation}
compress to $z_jF_c^\dagger+\overline{z_j}F_c$. By Lemma~\ref{lem:local-ops}(a), we can realize the two terms of $\lvert z_j\rvert^2=\tau^2a_k^2+\tau^2\beta^2a_l^2$ separately on the two auxiliaries. The mediator diagonal $F_c^\dagger F_c+\nu P_D$ is attainable by construction. The sum of the absolute values of the coefficients of $\widetilde S_e^c$, and hence its norm, is uniformly bounded for $0<\tau\le1$.

The recurrence gives $\ker L_j^c=\operatorname{span}\{\lvert\phi_j\rangle\}$, so $\ker L_e^c=\im W_{c,e}$. At $\tau=0$, each $L_j^c=F_c^\dagger F_c$ has gap $\min_r f_r^2>0$. As in Lemma~\ref{lem:site}, continuity gives a uniform gap for small $\tau$. The first bound in~\eqref{eq:med-bounds} follows since $P_DF_c=0$ and
\begin{equation}
  S_j^c-L_j^c=(\nu+\lvert z_j\rvert^2)P_D\succeq 0.
\end{equation}

By~\eqref{eq:phij}, $\lVert P_r\lvert\phi_j\rangle\rVert\le C\tau^r$ and $\langle0\vert\phi_j\rangle=1+O(\tau^2)$, so $\lVert\lvert\phi_j\rangle-\lvert0\rangle\rVert\le C\tau$. Since $L_j^c\lvert\phi_j\rangle=0$,
\begin{equation}\label{eq:med-residual}
  \langle\phi_j\rvert S_j^c\lvert\phi_j\rangle
  =(\nu+\lvert z_j\rvert^2)\lvert\langle D\vert\phi_j\rangle\rvert^2
  =O(\tau^{2D}).
\end{equation}
The second bound follows since the projectors $\Pi_j$ are mutually orthogonal.
\end{proof}

\subsection{Realizing the diagonal table with local fields}\label{sec:med-readout}

We now combine the previous two sections to realize the table $\Gamma_e$. Section~\ref{sec:distinguish} chose the $z_j$ so that the values $\lvert z_j\rvert^2=\eta\theta_j$ distinguish all occupation pairs $j=(k,l)$, and Section~\ref{sec:med-encoding} constructed a penalty that favors the mediator state $\lvert\phi_j\rangle$ when the auxiliaries have occupations $j$. It remains to choose local $Z$ fields (and a scalar) on the mediator whose expected energy in each state $\lvert\phi_j\rangle$ is the table entry $g_j$. Since the rescaled occupation probabilities of $\lvert\phi_j\rangle$ are close to the powers $\theta_j^r$, this is a slightly perturbed polynomial interpolation problem at the distinct points $\theta_j$, which Proposition~\ref{prop:readout} solves exactly.

Let $I_{\mathrm{aux}}$ denote the identity on both auxiliaries. Since the projectors $\Pi_j$ are mutually orthogonal, any mediator operator $O$ compresses to
\begin{equation}\label{eqn:Og}
  W_{c,e}^\dagger(I_{\mathrm{aux}}\otimes O)W_{c,e}
  =\sum_j\langle\phi_j\rvert O\lvert\phi_j\rangle\,\Pi_j.
\end{equation}
This brings us to the culmination of our construction --- if we can find $O_g$ with $\langle\phi_j\rvert O_g\lvert\phi_j\rangle=g_j$ for every $j=(k,l)$, where $g_j=g_{kl}$ are the table entries from Proposition~\ref{prop:table}, then the compression of $O_g$ gives $\Gamma_e$, which in turn compresses to $K_e$ by~\eqref{eq:table}.

In Section~\ref{sec:table}, rescaling the compressed occupation projectors gave $\widehat M_{a,k}=N_k+O(t^2)$. Here, rescaling the occupation probabilities in~\eqref{eq:phij} gives
\begin{equation}
  C_r\eta^{-r}\langle\phi_j\rvert P_r\lvert\phi_j\rangle
  =\frac{\theta_j^r}{\mathcal N(\eta\theta_j)}=\theta_j^r+O(\eta).
\end{equation}
Since the interpolation points are distinct, the vectors $(\theta_j^r)_j$ for $0\le r<D$ form a basis of $\R^D$. We can therefore interpolate any real table. We now show how to do this with local $Z$ fields.

\begin{proposition}[Realizing the diagonal table with local $Z$ fields]\label{prop:readout}
For sufficiently small $\tau>0$ and any real table $g=(g_j)$, we can realize a mediator operator $O_g$ using only single-qubit $Z$ fields and a scalar. The operator depends linearly on $g$ and satisfies
\begin{equation}\label{eq:readout}
  W_{c,e}^\dagger(I_{\mathrm{aux}}\otimes O_g)W_{c,e}=\sum_j g_j\Pi_j=\Gamma_e.
\end{equation}
\end{proposition}

\begin{proof}
The diagonal projectors $P_r$ are not attainable, since they violate~\eqref{eq:constraint}, so we correct them at level $D$. Writing $\ell_r=(-1)^r \ekw{r}$, we obtain the attainable diagonals
\begin{equation}\label{eq:Rr}
  R_r=P_r-\frac{\ell_r}{\ell_D}P_D\qquad (0\le r<D).
\end{equation}
Since $r<D$ and $\mathcal N(0)=1$, the rescaled expectations satisfy
\begin{equation}\label{eq:Vand}
  \mathcal{V}_{jr}(\eta)
  := C_r \eta^{-r} \langle\phi_j \rvert R_r \lvert\phi_j\rangle
  = \frac{\theta_j^r - \frac{\ell_r C_r}{\ell_D C_D} \eta^{D-r} \theta_j^D}{\mathcal{N}(\eta\theta_j)}
  = \theta_j^r+O(\eta).
\end{equation}
As $\eta\to0$, the entry in row $j$ and column $r$ tends to the $r$th power $\theta_j^r$ of the $j$th interpolation point, so $\mathcal V(\eta)$ converges to the $D\times D$ Vandermonde matrix $(\theta_j^r)_{j,r}$ with $0\le r<D$. This matrix is invertible since the $\theta_j$ are distinct by Lemma~\ref{lem:med-prep}, so $\mathcal V(\eta)^{-1}$ is uniformly bounded for small $\eta>0$. Set
\begin{equation}\label{eq:Og}
  y = \mathcal{V}(\eta)^{-1} g, \qquad
  O_g = \sum_{r=0}^{D-1} C_r \eta^{-r} y_r R_r.
\end{equation}
Then $O_g$ depends linearly on $g$ and $\langle\phi_j\rvert O_g\lvert\phi_j\rangle=(\mathcal V(\eta)y)_j=g_j$, proving~\eqref{eq:readout}. Note that inverting $\mathcal V(\eta)$ is precisely the promised interpolation step: in the limit $\eta\to0$, the system $\mathcal V(\eta)y=g$ states that the polynomial $p(\theta)=\sum_{r=0}^{D-1}y_r\theta^r$ satisfies $p(\theta_j)=g_j$ for every $j$, so the local $Z$ fields in $O_g$ encode the coefficients $y_r$ of the polynomial interpolating the table!

Finally, it remains to realize $O_g$ on the qubit chain and to bound its norm for later use in Section~\ref{sec:energy}. Each $R_r$ satisfies~\eqref{eq:constraint} and is therefore attainable by Appendix~\ref{app:nu}, so we can fix a qubit realization $\widetilde R_r$ using local $Z$ fields and a scalar. Set $\widetilde O_g=\sum_{r=0}^{D-1}C_r\eta^{-r}y_r\widetilde R_r$. Since $\lVert y\rVert_\infty\le C\lVert g\rVert_\infty$, the coefficient of $\widetilde R_r$ is at most $C\lVert g\rVert_\infty\tau^{-2r}$ in magnitude. By the proof of Lemma~\ref{lem:med}, $\lVert P_r\lvert\phi_j\rangle\rVert\le C\tau^r$ for all $0\le r\le D$, so $\lVert R_r\lvert\phi_j\rangle\rVert\le C(\tau^r+\tau^D)\le C\tau^r$. Summing over $r$ gives
\begin{equation}\label{eq:readout-norms}
\begin{aligned}
  \lVert O_g\rVert &\le\lVert\widetilde O_g\rVert\le C\lVert g\rVert_\infty\tau^{-2(D-1)},\\
  \lVert(I_{\mathrm{aux}}\otimes O_g)W_{c,e}\rVert
  &=\max_j\lVert O_g\lvert\phi_j\rangle\rVert\le C\lVert g\rVert_\infty\tau^{-(D-1)}.
\end{aligned}
\end{equation}
Here, recall from Section~\ref{sec:notation} that $\lVert g\rVert_\infty=\max_j\lvert g_j\rvert$ is the largest absolute value of a table entry.
\end{proof}

\section{Combining the blocks and controlling the energy}\label{sec:energy}

In Sections~\ref{sec:site} and~\ref{sec:med}, we showed that successive compressions of the mediator fields recover each interaction $K_e$ exactly. To control the ground energy of the full qubit Hamiltonian, we must choose penalties strong enough to suppress leakage from the encoded subspaces while keeping the residual energy within them small. We use the Projection Lemma to balance these two errors.

More concretely, Sections~\ref{sec:site} and~\ref{sec:med} studied one site and one edge at a time, and supplied three ingredients: site penalties that encode each qudit (Lemma~\ref{lem:site}), mediator penalties that tie a mediator state $\lvert\phi_j\rangle$ to each pair $j$ of auxiliary occupations (Lemma~\ref{lem:med}), and local $Z$ fields that realize the table for $K_e$ on these states (Proposition~\ref{prop:readout}). In Section~\ref{sec:strengths}, we combine these with the block Hamiltonians of Section~\ref{sec:blocks} into a single Hamiltonian $H_*$ on the whole chain. In Section~\ref{sec:energy-bound}, we show that the ground energy of $H_*$ is close to that of $K=\sum_e K_e$ by applying the Projection Lemma four times: to the blocks, the mediators, the odd sites and finally the even sites. The penalty at each step must dominate all terms that remain after it, so we choose the strengths in the reverse order, starting with the even sites.

\subsection{Coupling and penalty strengths in the full qubit Hamiltonian}\label{sec:strengths}

Let $H_{\mathrm{blk}}$ be the sum of the block Hamiltonians $\Hw$ over all data, auxiliary, and mediator blocks. Writing $\widetilde{S}_i = \widetilde{S}_{d_i}(t_i)$, we define the full qubit Hamiltonian as
\begin{equation}\label{eq:Hstar}
  H_*
  = \Delta_p H_{\mathrm{blk}}
  + \Delta_c \sum_e \widetilde{S}_e^c
  + \sum_i \Delta_i \widetilde{S}_i
  + \sum_e \widetilde{O}_{g_e}.
\end{equation}
The first term penalizes states outside the ground space of each block. Within the block ground spaces, the second term penalizes deviations from the mediator state $\lvert\phi_j\rangle$ for each pair $j=(k,l)$ of auxiliary occupations. The third term penalizes deviations from the encoded subspace $\im W_i$ at each site $i$. The last term realizes the table $g_e$ assigned to each $K_e$ by Proposition~\ref{prop:table}.

The coupling strengths $t_i$ and $\tau$ control the site and mediator encodings, respectively, while $\Delta_p$, $\Delta_c$ and $\Delta_i$ set the block, mediator and site penalty strengths. Both $t_i$ and $\Delta_i$ depend only on the parity of $i$. Once we fix $n$ and these parameters, only the last term depends on $K$. Table~\ref{tab:terms} lists the physical interactions in each term of $H_*$ and their scales in terms of these parameters and $G_*=\max_e\lVert g_e\rVert_\infty$, the largest absolute value of an entry in any edge table. We will use these scales in Section~\ref{sec:proof-red} to bound the coefficients of $H_*$.

\begingroup
\setlength{\intextsep}{6pt}
\setlength{\abovecaptionskip}{5pt}
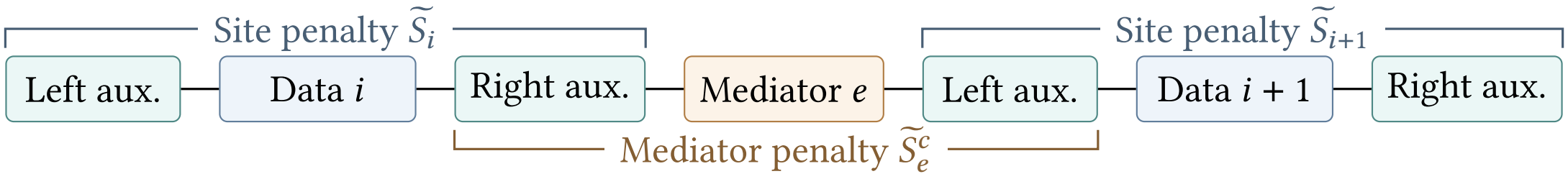
\begin{figure}[!tbp]
\centering
\begin{tikzpicture}[
  font=\small, node distance=3.5mm,
  block/.style={rounded corners=2pt, minimum height=6mm, inner xsep=4pt, draw},
  aux/.style={block, draw=auxborder, fill=auxfill, minimum width=16mm},
  data/.style={block, draw=databorder, fill=datafill, minimum width=18mm},
  span label/.style={fill=white, inner xsep=4pt, inner ysep=0pt, font=\small}
]
  \node[aux] (a) {Left aux.};
  \node[data, right=of a] (b) {Data $i$};
  \node[aux, right=of b] (c) {Right aux.};
  \node[block, draw=medborder, fill=medfill, right=of c] (d) {Mediator $e$};
  \node[aux, right=of d] (f) {Left aux.};
  \node[data, right=of f] (g) {Data $i+1$};
  \node[aux, right=of g] (h) {Right aux.};
  \foreach \u/\v in {a/b,b/c,c/d,d/f,f/g,g/h}
    \draw[semithick] (\u.east) -- (\v.west);
  \foreach \u/\v/\idx in {a/c/i,f/h/{i+1}}
    \draw[semithick, databorder!75!black]
      ([yshift=2pt]\u.north west) -- ++(0,5pt)
      -- node[span label] {Site penalty $\widetilde S_{\idx}$}
      ([yshift=7pt]\v.north east) -- ++(0,-5pt);
  \draw[semithick, medborder!75!black]
    ([yshift=-2pt]c.south west) -- ++(0,-5pt)
    -- node[span label] {Mediator penalty $\widetilde S_e^c$}
    ([yshift=-7pt]f.south east) -- ++(0,5pt);
\end{tikzpicture}
\caption{Site and mediator penalties overlap on the auxiliary blocks.}
\label{fig:penalty-supports}
\end{figure}

\begin{table}[!htbp]
  \centering
  \caption{Physical interactions and their scales in $H_*$, where $G_* = \max_e \lVert g_e\rVert_\infty$.}
  \label{tab:terms}
  \vspace{4pt}
  \small
  \renewcommand{\arraystretch}{1.13}
  \begin{tabular*}{\linewidth}{@{\extracolsep{\fill}}clll@{}}
    \toprule
    \textbf{Term} & \textbf{Support} & \textbf{Pauli terms} & \textbf{Scale} \\
    \midrule
    $H_{\mathrm{blk}}$ & Within each block & $ZZ$, $XX+YY$, $Z$ fields, scalar & $\Delta_p$ \\
    \midrule[0.3pt]
     & Auxiliary & $Z$ fields, scalar & $\Delta_i$ \\
    $\widetilde{S}_i$ & Data--auxiliary pair $(j,b)$ & $u X_j X_b + v Y_j Y_b + 2X_b + Y_b$ & $\Delta_i t_i$ \\
     & Data block & $XX, YY$, local $X,Y,Z$, scalar & $\Delta_i t_i^2$ \\
    \midrule[0.3pt]
     & Mediator & $Z$ fields, scalar & $\Delta_c$ \\
    $\widetilde{S}_e^c$ & Auxiliary--mediator pairs & $(2I+Z_L)X_1 + \beta Y_D(2I+Z_R)$ & $\Delta_c\tau$ \\
     & Both auxiliary blocks & $Z$ fields, scalar & $\Delta_c\tau^2$ \\
    \midrule[0.3pt]
    $\widetilde{O}_{g_e}$ & Mediator & $Z$ fields, scalar & $\le C G_* \tau^{-8190}$ \\
    \bottomrule
  \end{tabular*}
\end{table}
\endgroup

Although compressing the interaction terms exactly recovers the input qudit Hamiltonian $K=\sum_e K_e$ of Lemma~\ref{lem:red}, the ground state of the physical Hamiltonian need not lie in the encoded subspace. To bound the resulting error in the ground energy, we apply the Projection Lemma to the blocks, mediators, odd sites and even sites in turn in Section~\ref{sec:energy-bound} (Proposition~\ref{prop:energy}).

The analysis in Section~\ref{sec:energy-bound} faces two difficulties, which determine the order of compression and our choice of coupling and penalty strengths. First, if we compressed all sites at once with a common coupling strength $t$, each endpoint would contribute a factor $t^{-126}$ to the worst-case bound in~\eqref{eq:table}. A penalty strong enough to dominate the resulting $t^{-252}$ bound would make the residual energy bound $C\Delta t^{128}$ from~\eqref{eq:site-bounds} too large. When we compress the odd sites first, their occupation probabilities cancel the inverse powers of $t_{\mathrm{odd}}$, leaving only the factor $t_{\mathrm{even}}^{-126}$.

Second, increasing the penalty strength reduces leakage but can increase the residual energy. To balance these errors, we choose the strengths recursively in reverse order of compression. Table~\ref{tab:scales} gives our choices in terms of a single parameter $0<s<1$. We justify them in the proof of Proposition~\ref{prop:energy}.

\begin{table}[!htbp]
  \centering
  \caption{Coupling and penalty strengths in reverse order of compression.}
  \label{tab:scales}
  \vspace{4pt}
  \small
  \renewcommand{\arraystretch}{1.2}
  \begin{tabular*}{0.8\linewidth}{@{\extracolsep{\fill}}lll@{}}
    \toprule
    \textbf{Step} & \textbf{Coupling strength} & \textbf{Penalty strength} \\
    \midrule
    Even sites & $t_{\mathrm{even}} = s$ & $\Delta_{\mathrm{even}} = s^{-127}$ \\
    Odd sites & $t_{\mathrm{odd}} = s\,t_{\mathrm{even}}^{126}$ & $\Delta_{\mathrm{odd}} = t_{\mathrm{even}}^{-126}t_{\mathrm{odd}}^{-127}$ \\
    Mediators & $\tau = s/\Delta_{\mathrm{odd}}$ & $\Delta_c = \Delta_{\mathrm{odd}}\tau^{-8191}$ \\
    Blocks & --- & $\Delta_p = \Delta_c^2/s$ \\
    \bottomrule
  \end{tabular*}
\end{table}

\subsection{Bounding the ground-energy error}\label{sec:energy-bound}

We compare the ground energies along the sequence
\begin{equation}
  H_0 = H_* \longrightarrow H_1 \longrightarrow H_2 \longrightarrow H_3 \longrightarrow H_4 = K.
\end{equation}
Write $S_i=S_{d_i}(t_i)$ and $W_i=W_{d_i}(t_i)$. Omitting identities on the remaining sites, let
\begin{equation}
  W_{\mathrm{odd}}=\bigotimes_{i\text{ odd}} W_i,\qquad
  W_{\mathrm{even}}=\bigotimes_{i\text{ even}} W_i.
\end{equation}
Split the site penalties by parity and set
\begin{equation}\label{eq:BV}
  B=\sum_i\Delta_i S_i=B_{\mathrm{odd}}+B_{\mathrm{even}},\qquad
  \Gamma=\sum_e\Gamma_e,\qquad
  \Gamma'=W_{\mathrm{odd}}^\dagger\Gamma W_{\mathrm{odd}}.
\end{equation}
The intermediate Hamiltonians are
\begin{equation}
  H_1=\Delta_c\sum_e S_e^c+B+\sum_e O_{g_e},\qquad
  H_2=B+\Gamma,\qquad
  H_3=B_{\mathrm{even}}+\Gamma'.
\end{equation}
Table~\ref{tab:steps} gives the decomposition $H_{k-1}=\Delta S+V$ at each step. The mediator and site penalties share auxiliary blocks (Figure~\ref{fig:penalty-supports}), so compressing the mediators can also change the site penalties $B$. We denote this change by $\mathcal E_c$.

\begin{table}[!htbp]
  \centering
  \caption{The four applications of the Projection Lemma.}
  \label{tab:steps}
  \vspace{4pt}
  \small
  \renewcommand{\arraystretch}{1.2}
  \begin{tabular*}{\linewidth}{@{\extracolsep{\fill}}llll@{}}
    \toprule
    \textbf{Step} & \textbf{Penalty $\Delta S$} & \textbf{Perturbation $V$} & \textbf{Compression $W^\dagger V W$} \\
    \midrule
    Blocks & $\Delta_p H_{\mathrm{blk}}$ & $H_0-\Delta_p H_{\mathrm{blk}}$ & $H_1$ \\
    Mediators & $\Delta_c\sum_e S_e^c$ & $B+\sum_e O_{g_e}$ & $H_2+\mathcal E_c$ \\
    Odd sites & $B_{\mathrm{odd}}$ & $B_{\mathrm{even}}+\Gamma$ & $H_3$ \\
    Even sites & $B_{\mathrm{even}}$ & $\Gamma'$ & $H_4=K$ \\
    \bottomrule
  \end{tabular*}
\end{table}

\begin{proposition}[Ground energy before rounding]\label{prop:energy}
Suppose $\lVert K_e\rVert \le 1$ for every edge $e$. There are universal constants $s_*, C_* > 0$ such that, for $0 < n s \le s_*$, the coupling and penalty strengths in Table~\ref{tab:scales} give
\begin{equation}\label{eq:energy-master}
  \bigl\lvert \lmin(H_*) - \lmin(K) \bigr\rvert \le C_* n^2 s.
\end{equation}
\end{proposition}

\begin{proof}
In each row of Table~\ref{tab:steps}, let $W$ be the tensor product of the local isometries and set $Q=I-WW^\dagger$ as in Lemma~\ref{lem:proj}. The corresponding penalties act on disjoint registers. In the mediator step, this holds because adjacent edges use distinct auxiliaries. Summing the local bounds from Lemmas~\ref{lem:block}, \ref{lem:site} and~\ref{lem:med} therefore gives $S\succeq\gamma Q$ for some universal $\gamma>0$.

\begin{samepage}
We rewrite the projection bound~\eqref{eq:proj} as
\begin{equation}
  E-\frac{b_*^2/\Delta}{\gamma-2\lVert V\rVert/\Delta}
  \;\le\; \lmin(H) \;\le\; E+\Delta\rho.
\end{equation}
For sufficiently small $ns$, the first bound below ensures that the denominator is at least $\gamma/2$. The other two then give an error of $O(n^2s)$ on each side.
\begin{equation}\label{eq:step-aim}
  \frac{\lVert V\rVert}{\Delta} \le C n s, \qquad
  \frac{b_*^2}{\Delta} \le C n^2 s, \qquad
  \Delta\rho \le C n s.
\end{equation}
\end{samepage}

We check~\eqref{eq:step-aim} for each row of Table~\ref{tab:steps}. First, by~\eqref{eq:table} and Table~\ref{tab:scales},
\begin{equation}\label{eq:Gstar}
  G_* \le C t_{\mathrm{odd}}^{-126}s^{-126}\le C\Delta_{\mathrm{odd}}.
\end{equation}

\smallskip\noindent\textbf{Blocks.}
Compressing to the block ground spaces gives $H_1$ with $\rho=0$. By~\eqref{eq:readout-norms}, \eqref{eq:Gstar} and Table~\ref{tab:scales}, $\lVert\widetilde O_{g_e}\rVert\le C\Delta_c\tau$. Since the unscaled site and mediator penalties have uniformly bounded norm,
\begin{equation}
  \lVert V\rVert\le Cn\bigl(\Delta_c+\Delta_{\mathrm{odd}}+\Delta_c\tau\bigr)\le Cn\Delta_c.
\end{equation}
Since $b_*\le\lVert V\rVert$, taking $\Delta_p=\Delta_c^2/s$ gives $b_*^2/\Delta_p\le Cn^2s$ and $\lVert V\rVert/\Delta_p\le Cns$.

\smallskip\noindent\textbf{Mediators.}
Write $W_c=\bigotimes_e W_{c,e}$, with the identity on the data blocks understood. Since $\lVert B\rVert\le Cn\Delta_{\mathrm{odd}}$,~\eqref{eq:readout-norms} and~\eqref{eq:Gstar} give
\begin{equation}
  \lVert V\rVert\le Cn\Delta_{\mathrm{odd}}\tau^{-8190},\qquad
  b_*\le\lVert VW_c\rVert\le Cn\Delta_{\mathrm{odd}}\tau^{-4095}.
\end{equation}
By~\eqref{eq:med-bounds}, $\rho\le Cn\tau^{8192}$. To balance the powers of $\tau$, we take $\Delta_c=\Delta_{\mathrm{odd}}\tau^{-8191}$, so that
\begin{equation}
  \frac{\Delta_{\mathrm{odd}}^2\tau^{-8190}}{\Delta_c}
  =\Delta_c\tau^{8192}=\Delta_{\mathrm{odd}}\tau=s.
\end{equation}
We also have $\lVert V\rVert/\Delta_c\le Cn\tau\le Cns$.

By~\eqref{eq:readout}, each $O_{g_e}$ compresses to $\Gamma_e$, leaving only the error $\mathcal E_c=W_c^\dagger(B\otimes I_c)W_c-B$. Let $J$ be the isometry that adds a mediator in state $\lvert0\rangle$ to each edge. The proof of Lemma~\ref{lem:med} gives $\lVert\lvert\phi_j\rangle-\lvert0\rangle\rVert\le C\tau$, so telescoping over the mediators gives $\lVert W_c-J\rVert\le Cn\tau$. Since $J^\dagger(B\otimes I_c)J=B$,
\begin{equation}\label{eq:Ec}
  \lVert\mathcal E_c\rVert\le 2\lVert B\rVert\lVert W_c-J\rVert
  \le Cn^2\Delta_{\mathrm{odd}}\tau=Cn^2s.
\end{equation}

\smallskip\noindent\textbf{Odd sites.}
By~\eqref{eq:Gstar}, $\lVert V\rVert\le Cn(\Delta_{\mathrm{even}}+G_*)\le Cn s^{-126}t_{\mathrm{odd}}^{-126}$. Since $B_{\mathrm{even}}$ acts only on even sites, it is unchanged by the odd-site compression and contributes nothing to $b_*$. Let $k$ and $l$ denote the occupations at the odd and even endpoints of each edge. The amplitude $O(t_{\mathrm{odd}}^k)$ (proof of Lemma~\ref{lem:site}) cancels one factor of $t_{\mathrm{odd}}^{-k}$ in~\eqref{eq:table}. Thus
\begin{equation}
  b_*\le\sum_e\lVert\Gamma_e W_{\mathrm{odd}}\rVert
  \le Cn\sum_{k,l=0}^{63} t_{\mathrm{odd}}^{-k}s^{-2l}
  \le Cn s^{-126}t_{\mathrm{odd}}^{-63}.
\end{equation}
By~\eqref{eq:site-bounds}, $\rho\le Cn t_{\mathrm{odd}}^{128}$. Here $\Delta_{\mathrm{odd}}=s^{-126}t_{\mathrm{odd}}^{-127}$ balances the powers of $t_{\mathrm{odd}}$ in the two error bounds, giving
\begin{equation}
  \frac{s^{-252}t_{\mathrm{odd}}^{-126}}{\Delta_{\mathrm{odd}}}
  =\Delta_{\mathrm{odd}}t_{\mathrm{odd}}^{128}=s^{-126}t_{\mathrm{odd}}=s.
\end{equation}
Moreover, $\lVert V\rVert/\Delta_{\mathrm{odd}}\le Cn t_{\mathrm{odd}}\le Cns$.

\smallskip
\begin{samepage}
\noindent\textbf{Even sites.}
In $\Gamma'=W_{\mathrm{odd}}^\dagger\Gamma W_{\mathrm{odd}}$, the amplitude at the odd endpoint $i$ enters twice, cancelling both factors of $t_{\mathrm{odd}}^{-k}$ in~\eqref{eq:table}. Thus
\begin{equation}
  \lvert g_{kl}\rvert\lVert M_{i,k}\rVert
  =\lvert g_{kl}\rvert\lVert\Pi_{i,k}W_i\rVert^2
  \le Ct_{\mathrm{odd}}^{-2k}s^{-2l}t_{\mathrm{odd}}^{2k}=Cs^{-2l}.
\end{equation}
Hence $\lVert V\rVert\le Cns^{-126}$. The amplitude at the even endpoint gives
\begin{equation}
  b_*\le\lVert\Gamma'W_{\mathrm{even}}\rVert
  \le Cn\sum_{l=0}^{63}s^{-2l}s^l\le Cns^{-63}.
\end{equation}
By~\eqref{eq:site-bounds}, $\rho\le Cns^{128}$. Choosing $\Delta_{\mathrm{even}}=s^{-127}$ makes $s^{-126}/\Delta_{\mathrm{even}}=\Delta_{\mathrm{even}}s^{128}=s$. The final compression gives $K$ by~\eqref{eq:table}.
\end{samepage}

For sufficiently small $s_*$, Lemma~\ref{lem:proj} and~\eqref{eq:step-aim} bound the ground-energy error at each compression by $Cn^2s$. The mediator step compares $H_1$ with $H_2+\mathcal E_c$, whose ground energy differs from that of $H_2$ by at most $\lVert\mathcal E_c\rVert$. Thus, by the triangle inequality and~\eqref{eq:Ec},
\begin{align}
  \bigl|\lmin(H_*)-\lmin(K)\bigr|
  &\le \sum_{k=1}^4 \bigl|\lmin(H_{k-1})-\lmin(H_k)\bigr|\nonumber\\
  &\le 4Cn^2s+\lVert\mathcal E_c\rVert
  \le C_*n^2s. \qedhere
\end{align}
\end{proof}

\section{From the physical chain to QMA-completeness}\label{sec:decision}

It remains to put $H_*$ in XYZ form and compute its coefficients to sufficient precision in polynomial time. In Section~\ref{sec:proof-red}, we do so in three steps, which together prove the reduction of Lemma~\ref{lem:red}. First, we choose the parameter $s$ from Table~\ref{tab:scales} in terms of $n$ and the target precision $\delta$, and compute the edge tables $g_e$ by solving a fixed-size linear system for each edge. Second, we rotate the Pauli axes by single-qubit Clifford unitaries, which leaves only $XX$, $YY$ and $ZZ$ couplings and local fields. Third, we round the coefficients to $O(\log(n/\delta))$ bits and use Proposition~\ref{prop:energy} to bound the total error in the ground energy. In Section~\ref{sec:proof-thm}, we apply this reduction with $\delta=1/n$ to the $\mathsf{QMA}$-hard eight-level chains of~\cite{HNN13}, absorb the scalar $c$ into the thresholds, and conclude that the problem is $\mathsf{QMA}$-complete (Theorem~\ref{thm:QMA}).

\subsection{Proof of Lemma~\ref{lem:red}}\label{sec:proof-red}

\begin{proof}
\textbf{Computing the edge tables.}
Choose a power of two $s=\Theta(\delta/n^2)$ small enough that $ns\le s_*$, $C_*n^2s\le\delta/8$ and $C_Kns^2\le\delta/32$, where $C_K$ is the constant in the approximation bound below.

Write $G_i=G_{d_i}(t_i)$ and $N_{i,k}=N_{d_i,k}(t_i)$. To avoid computing matrix inverse square roots, we omit the factors $G_i^{-1/2}$ when solving for the edge tables. The result is the exact table not for $K_e$, but for a nearby interaction $K'_e$. This suffices, since we show below that replacing every $K_e$ by $K'_e$ changes the ground energy by at most $\delta/32$. On each edge $e=(i,i+1)$, we solve
\begin{equation}\label{eq:unnorm-sys}
  \sum_{k,l=0}^{63} \widehat{g}_{kl}\, N_{i,k}\otimes N_{i+1,l}=K_e
\end{equation}
and rescale the solution using~\eqref{eq:gkl-rescale}. The system is invertible by the proof of Proposition~\ref{prop:table}. It has fixed dimension over a fixed algebraic number field, so we can solve it exactly in polynomial time.

The site isometries remain unchanged, so the resulting table realizes $K'_e=R_e K_e R_e$, where $R_e=G_i^{-1/2}\otimes G_{i+1}^{-1/2}$. By~\eqref{eq:Td}, $G_i\succeq I$ and $G_i=I+O(s^2)$, so $\lVert R_e\rVert\le1$ and $R_e=I+O(s^2)$. Thus $\lVert K'_e\rVert\le1$ and $\lVert K'_e-K_e\rVert\le C_Ks^2$. For $K'=\sum_e K'_e$, this gives $\lVert K'-K\rVert\le C_Kns^2\le\delta/32$. We construct $H_*(K')$ as in~\eqref{eq:Hstar}. Proposition~\ref{prop:energy} then gives
\begin{equation}
  \bigl|\lmin(H_*(K'))-\lmin(K')\bigr|\le C_*n^2s\le\delta/8.
\end{equation}

\smallskip\noindent\textbf{Putting the Hamiltonian in XYZ form.}
Only the auxiliary--mediator interactions in~\eqref{eq:med-contacts} mix Pauli axes: they contain the products $Z_LX_1$ and $Y_DZ_R$, which act with different Pauli operators on the two neighboring qubits, whereas the XYZ form~\eqref{eq:HXYZ} allows only $XX$, $YY$ and $ZZ$ couplings. We therefore rotate the Pauli axes locally to turn these products into couplings of the allowed form. The table specifies the local changes of basis. We apply the indicated single-qubit Clifford uniformly within each site (including its auxiliaries) and each mediator. We label each edge $(i,i+1)$ and its mediator by the parity of $i$.
\begin{equation}
  \begin{array}{@{}lccc@{}}
    \toprule
    \text{Group} & X & Y & Z \\
    \midrule
    \text{Odd site} & -Z & Y & X \\
    \text{Even site} & X & -Z & Y \\
    \text{Odd mediator} & X & Y & Z \\
    \text{Even mediator} & Y & -X & Z \\
    \bottomrule
  \end{array}
\end{equation}
Let $U$ denote the resulting unitary. On odd edges, $Z\otimes X$ and $Y\otimes Z$ become $X\otimes X$ and $Y\otimes Y$, respectively. On even edges, they become $Y\otimes Y$ and $-X\otimes X$. All other two-qubit terms retain XYZ form, and $U$ leaves every mediator $Z$ operator unchanged.

\smallskip\noindent\textbf{Computing and rounding the coefficients.}
We solve the fixed-size system in~\eqref{eq:Og} on each edge in polynomial time over a fixed number field. By Table~\ref{tab:terms} and~\eqref{eq:Gstar}, the coefficients of $U H_*(K')U^\dagger$ are polynomially bounded in $n$ and $\delta^{-1}$. Since there are $O(n)$ Pauli terms, rounding the coefficients to $O(\log(n/\delta))$ bits suffices to keep the total operator norm error below $\delta/32$. Write the rounded Hamiltonian as $H_{\mathrm{XYZ}}+cI$, where $c$ is the rounded coefficient of the identity. For fixed $n$ and $\delta$, only $c$ and the mediator $Z$ fields depend on $K$ by Proposition~\ref{prop:readout}.

Unitary invariance of the ground energy, Proposition~\ref{prop:energy} and $\lVert K'-K\rVert\le\delta/32$ now give
\begin{equation}
  \bigl\lvert \lmin(H_{\mathrm{XYZ}}) + c - \lmin(K) \bigr\rvert
  \le \frac{\delta}{32} + \frac{\delta}{8} + \frac{\delta}{32}
  = \frac{3\delta}{16} < \frac{\delta}{4}. \qedhere
\end{equation}
\end{proof}

\subsection{Proof of Theorem~\ref{thm:QMA}}\label{sec:proof-thm}

\begin{proof}[Proof of Theorem~\ref{thm:QMA}]
Hallgren, Nagaj and Narayanaswami~\cite{HNN13} proved $\mathsf{QMA}$-hardness for eight-level chains with polynomially bounded interactions and an inverse-polynomial promise gap.\footnote{For a history of $T$ configurations, the output energy is the rejection probability divided by $T$~\cite[Eq.~(42)]{HNN13}. In each application of their Eq.~(43), polynomially bounded penalties suffice to make the gap $J>2\lVert H_1\rVert+8T\lVert H_1\rVert^2$, where $H_1$ is the perturbation. This reduces each error bound in Eqs.~(44), (46) and~(47) from $1/8$ to $1/(8T)$. With verifier errors at most $1/8$, the ground energy is at most $1/(8T)$ in YES instances and at least $7/(8T)-3/(8T)=1/(2T)$ in NO instances.}
By standard rounding and rescaling, we may assume that the entries of each $K_i$ have rational real and imaginary parts and that $\lVert K_i\rVert\le 1$, while retaining an inverse-polynomial promise gap. Appending polynomially many noninteracting qudits if necessary, we obtain a chain of length $n$ with thresholds $a,b$ satisfying $b-a\ge 1/n$.

Apply Lemma~\ref{lem:red} with $\delta=1/n$ and set
\begin{equation}\label{eq:thresholds}
  a' = a + \frac{\delta}{4} - c, \qquad
  b' = b - \frac{\delta}{4} - c.
\end{equation}
By~\eqref{eq:red}, the reduction preserves YES and NO instances, with $b'-a'=b-a-\delta/2\ge 1/(2n)$. Since $N=4229n-4222$, the output bit length and coefficient magnitudes are polynomial in $N$. Moreover, $N$ determines $n$ and $\delta$, so for each $N$ all couplings and all fields except the mediator $Z$ fields are fixed.

Dividing $H_{\mathrm{XYZ}}$ and both thresholds by a common upper bound on the coefficient magnitudes, chosen as a polynomial in $N$ alone so that the fixed couplings stay fixed, ensures that all couplings and fields have magnitude at most $1$ while preserving an inverse-polynomial gap. Membership in $\mathsf{QMA}$ follows from the standard Local Hamiltonian verifier~\cite{KSV02}.
\end{proof}

\section*{Acknowledgements}
SG and DR acknowledge support from the Deutsche Forschungsgemeinschaft (DFG), project 563388236 (Bridge-QS, SPP 2514). SG and GK acknowledge support from DFG project 572703436 (QPUP). SG additionally acknowledges support from EU QuantERA/DFG project 583918116 (SDPCODE), and BMFTR (PhoQuant).

\printbibliography

\clearpage
\appendix
\section{Attainable mediator diagonals and positivity of the correction}\label{app:nu}

We now prove the claims made around~\eqref{eq:constraint} in Section~\ref{sec:med-encoding}, namely that~\eqref{eq:constraint} characterizes the attainable mediator diagonals, and that the correction $\nu$ is positive.

\paragraph{Attainable diagonals.}
We use the polynomial representation from the proof of Lemma~\ref{lem:local-ops}(a) with $q=D$. Recall that $\bd$ is attainable exactly when the polynomial $P_{\bd}$ from~\eqref{eq:Pd} lies in the span of
\begin{equation}
  P(x)=\prod_{i=1}^D(1+w_ix),\qquad
  P_j(x)=w_jx\prod_{i\ne j}(1+w_ix)\quad(1\le j\le D).
\end{equation}
Since $w_1=w_D=1$, the product $P$ contains the factor $1+x$ twice, and each $P_j$ omits at most one of these two factors. Hence we can write $P=(1+x)Q$ and $P_j=(1+x)Q_j$ for polynomials $Q,Q_j$ of degree at most $D-1$. Moreover, $P_1=P_D$, so we may discard $P_D$. Dividing by the factor $1+w_Dx=1+x$ leaves
\begin{equation}
  Q(x)=\prod_{i=1}^{D-1}(1+w_ix),\qquad
  Q_j(x)=w_jx\prod_{\substack{1\le i\le D-1\\ i\ne j}}(1+w_ix)\quad(1\le j\le D-1).
\end{equation}
These are precisely the polynomials from the proof of Lemma~\ref{lem:local-ops}(a) for the $D-1$ weights $w_1,\dots,w_{D-1}$. Since these weights are pairwise distinct by~\eqref{eq:med-weights}, that proof shows that the $D$ polynomials $Q,Q_1,\dots,Q_{D-1}$ form a basis of the $D$-dimensional space of real polynomials of degree at most $D-1$.

We can now prove both directions. If $\bd$ is attainable, then $P_{\bd}$ is a linear combination of $P,P_1,\dots,P_D$ and hence divisible by $1+x$, so $P_{\bd}(-1)=0$. Conversely, if $P_{\bd}(-1)=0$, then $P_{\bd}=(1+x)R$ for a real polynomial $R$ of degree at most $D-1$. Expanding $R$ in the basis $Q,Q_1,\dots,Q_{D-1}$ and multiplying by $1+x$ expresses $P_{\bd}$ as a linear combination of $P,P_1,\dots,P_{D-1}$, so $\bd$ is attainable. Finally,~\eqref{eq:Pd} gives
\begin{equation}
  P_{\bd}(-1)=\sum_{r=0}^D(-1)^r\ekw{r}\,d_r,
\end{equation}
so the condition $P_{\bd}(-1)=0$ is precisely~\eqref{eq:constraint}.

\paragraph{Positivity of the correction.}
We show that the weights in~\eqref{eq:med-weights} give $\nu>0$. Write $e_r=\ekw{r}$ and $B_r=e_r(\bw_{\setminus 1})$ for the mediator weights. Then~\eqref{eq:Fw} gives $(F_c^\dagger F_c)_{0,0} = 0$ and $(F_c^\dagger F_c)_{r+1,r+1} = B_r^2/(e_r e_{r+1})$ for $0 \le r < D$. Since $D = 4096$ is even,~\eqref{eq:constraint} yields $e_D\nu + \sum_{r=0}^{D-1}(-1)^{r+1} B_r^2/e_r = 0$, so
\begin{equation}\label{eq:nu}
  \nu = \sum_{r=0}^{D-1} (-1)^r \frac{B_r^2}{e_D e_r}.
\end{equation}
To prove positivity, we bound the last two terms in~\eqref{eq:nu} together and the remaining terms in absolute value. Let $W_* = \prod_{i=1}^D w_i = e_D$, $\xi_1 = \sum_{i=2}^{D-1} w_i^{-1}$, and $\xi_2 = \sum_{2\le i<r\le D-1}(w_i w_r)^{-1}$. Expressing each product in terms of the omitted weights and using $w_1 = w_D = 1$ gives $B_{D-1} = W_*$, $e_{D-1} = W_*(2 + \xi_1)$, $B_{D-2} = W_*(1 + \xi_1)$, and $e_{D-2} = W_*(1 + 2\xi_1 + \xi_2)$. Since $\xi_2 \le \xi_1^2$ and $\xi_1 \ge 0$, the sum of the terms with $r = D-2, D-1$ is
\begin{equation}
  \frac{(1 + \xi_1)^2}{1 + 2\xi_1 + \xi_2} - \frac{1}{2 + \xi_1} \ge 1 - \frac{1}{2} = \frac{1}{2}.
\end{equation}
For $0 \le r \le D-3$, $B_r \le e_r$ and $\sum_{r=0}^{D-1} B_r = 2W_*\prod_{i=2}^{D-1}(1 + w_i^{-1})$ give
\begin{equation}
  \sum_{r=0}^{D-3} \frac{B_r^2}{e_D e_r}
  \le \frac{1}{W_*} \sum_{r=0}^{D-3} B_r
  = 2\prod_{i=2}^{D-1}(1 + w_i^{-1}) - 2 - \xi_1
  \le 2(e^{\xi_1} - 1) < \frac{2}{15},
\end{equation}
since $\xi_1 < (D-2)/(4D)^2 < 1/16$ by~\eqref{eq:med-weights} and $e^{\xi_1} \le (1 - \xi_1)^{-1} < 16/15$. Thus $\nu > 1/2 - 2/15 = 11/30$.

\end{document}